\documentclass[journal]{IEEEtran}

\usepackage{amsmath,amssymb,amsfonts}
\usepackage{amsthm}
\usepackage{mathtools}
\usepackage{bm}
\usepackage{booktabs}
\usepackage{graphicx}
\usepackage{cite}
\usepackage[hidelinks]{hyperref}

\newtheorem{theorem}{Theorem}

\newtheorem{proposition}{Proposition}

\newtheorem{definition}{Definition}
\newtheorem{remark}{Remark}
\theoremstyle{definition}
\newtheorem{example}{Example}
\theoremstyle{plain}

\newcommand{\R}{\mathbb{R}}
\newcommand{\one}{\mathbf{1}}
\newcommand{\calN}{\mathcal{N}}
\newcommand{\range}{\operatorname{range}}
\newcommand{\rad}{\operatorname{rad}}
\newcommand{\hop}{\operatorname{hop}}
\newcommand{\diam}{\operatorname{diam}}
\newcommand{\diag}{\operatorname{diag}}
\newcommand{\eps}{\varepsilon}

\hypersetup{pdftitle={Bumpless Transfer of Distributed Feedback Realizations},
            pdfauthor={Shengjun Zhang}}

\begin{document}

\title{Bumpless Transfer of Distributed Feedback Realizations}

\author{Shengjun~Zhang%
\thanks{The author is with the School of Artificial Intelligence, Hubei
University, Wuhan, China.  E-mail: \texttt{sj.zhang@hubu.edu.cn}.}
}

\maketitle

\begin{abstract}
In this paper, we investigate one-time switching between discrete-time feedback realizations with
different state coordinates and owners.  A finite-radius, phase-blind reset is
the control input, and post-switch query mismatch is the regulated output.  We
give an exact linear transfer test and a local-view impossibility condition.
For node-to-edge gradient tracking, they yield sharp communication--memory
tradeoffs on trees and paths.  When exact transfer is impossible, a periodic
dissipation inequality bounds the nonlinear closed-loop error, and an offline
SDP computes one reset for all phases.  On a 33-bus feeder, a radius-three reset
reduces the median worst-phase slack-power error of restart ninefold.
\end{abstract}

\begin{IEEEkeywords}
Bumpless transfer, reset control, switched systems, distributed control,
feedback realizations, distributed optimization.
\end{IEEEkeywords}

\section{Introduction}
\label{sec:introduction}

Feedback software is often replaced without stopping the surrounding loop.
Equivalent discrete-time realizations may store their states at different
locations or phases.  We ask whether a finite-radius, phase-blind jump map can
initialize the target so that it continues, or closely follows, the source
trajectory while both running laws remain fixed.

Distributed optimizers provide a concrete setting because they run as feedback
processes rather than as one-shot solvers
\cite{nedic2009subgradient,nedic2018distributedcontrol}.  Grid and 20-Hz robot
deployments retain primal and dual states across samples
\cite{ortmann2023deployment,stomberg2025cooperative}; upgrades and
repartitioning must therefore move state during operation.  Existing systems
assume a known correspondence between old and new state representations
\cite{saur2016controllerupgrades,liu2026liver}; here the target must be
reconstructed from locally available source information.

A checkpoint restores the same realization; it does not translate a node-owned
tracker into edge-owned memory.  Shadow execution duplicates updates and oracle
calls, whereas a restart discards tracker, dual, cached, and delay states.

The algorithm is the controlled system: its registers form the state, the
oracle closes the loop, and the reset is jump feedback evaluated from the
current distributed state.  Query error is the regulated output.  During the
jump the clock stops; the objective, oracle, and update laws stay fixed.

Classical bumpless-transfer and reset methods initialize a specified incoming
controller from centrally available signals
\cite{turner2000lqbumpless,poursafaei2012initialization,
zaccarian2005bumpless,raynaud2024antibump}; switched-system theory then studies
stability after the jump \cite{nesic2008reset,branicky1998multiple}.  Here the
source stores correction memory at nodes, while the target stores an equivalent
correction in edge-owned registers.  There is no register-by-register
correspondence: each edge owner must reconstruct its new memory from a
finite-radius local view.  Direct copying and interpolation do not preserve
behavior, while a centralized conversion violates locality.  Switched-consensus
and asynchronous-switching methods coordinate
mode changes or consensus outputs
\cite{ma2021distributedbumpless,lu2024asynchronousbumpless}.  Quadratic
invariance and localized system-level synthesis characterize or synthesize
spatial feedback laws and closed-loop responses
\cite{rotkowitz2006characterization,wang2018localizedsls}.  In these works the
operating laws are design variables; here both update laws are fixed, and only
the reset is designed.

Oracle equivalence characterizes compatible centralized initializations
\cite{lessard2025equivalence}; it does not address block-local computation or
a reset that works without a phase label.  Initialization-free and
open-network methods allow a transient after a change
\cite{yi2016initializationfree,deplano2026open}.  Local-view
indistinguishability determines whether the information required for an exact
reset is available \cite{linial1992local,naor1995local}.  The required reset
also depends on which internal variables the source retains.  For
adapt--then--combine diffusion, discarding an intermediate state can make
reconstruction depend on the nonlocal inverse $W^{-1}$
\cite{chen2012diffusion}; a similar dependence appears in EXTRA
\cite{shi2015extra,wulu2023extra}.  Convergence laws for gradient tracking,
exact diffusion, and push--pull do not determine transfer cost
\cite{nedic2017diging,yuan2019exactdiffusion,pu2021pushpull,
scaman2017optimal,bin2019systemgt}.

The contributions are threefold.
\begin{enumerate}
\item We formulate realization transfer as a reset-control problem for
discrete-time feedback computations.  A finite intersection test is necessary
and sufficient for phase-blind exact linear transfer, while a local-view
indistinguishability condition rules out deterministic local resets
\cite{willems1991behavior}.
\item For node-to-edge gradient tracking, we derive exact communication and
memory requirements on trees and paths.  The results show that behaviorally
equivalent realizations can have different transfer radii
\cite{kelner2009electric,schild2018localization,goranci2023electrical}.
\item When exact transfer is infeasible, we design a distributed jump-feedback
gain.  A periodic dissipation inequality maps its state jump to future query
energy, and an offline SDP chooses one local gain for all phases.  At the switch,
each owner only multiplies its current $r$-hop view by a stored block.  Cut--Gramian
and path results give lower bounds.
\end{enumerate}

\section{Feedback Realizations and Reset Control}
\label{sec:model}

\subsection{Realization state and handoff model}

\noindent\textbf{Assumption 1.}
Processors communicate synchronously over a fixed, connected, undirected graph
$G=(V,\mathcal E)$.  Each reset round carries information across at most one
edge, and messages are unrestricted.  During reset, the algorithm clock is
stopped: the phase is fixed, the oracle is not queried, and neither realization
is updated.

Consider two phase-periodic discrete-time oracle-feedback realizations,
indexed by $\ell\in\{a,b\}$,
\begin{align}
 \xi_\ell^+&=A_{\ell,\sigma}\xi_\ell+B_{\ell,\sigma}u_\ell,
 &y_\ell&=C_{\ell,\sigma}\xi_\ell+D_{\ell,\sigma}u_\ell,
 \label{eq:shell-a}\\
 u_\ell&=\Phi_\sigma(y_\ell),&\sigma&\leftarrow\sigma^+,
 \label{eq:oracle}
\end{align}
where $\xi_\ell\in\R^{n_\ell}$, $y_\ell\in\R^{n_y}$, and
$u_\ell\in\R^{n_u}$, with
$A_{\ell,\sigma}\in\R^{n_\ell\times n_\ell}$,
$B_{\ell,\sigma}\in\R^{n_\ell\times n_u}$,
$C_{\ell,\sigma}\in\R^{n_y\times n_\ell}$,
$D_{\ell,\sigma}\in\R^{n_y\times n_u}$, and
$\Phi_\sigma:\R^{n_y}\to\R^{n_u}$.  The finite phase set $\Sigma$ is cyclic,
and $\sigma^+$ denotes the successor of $\sigma\in\Sigma$.

\noindent\textbf{Assumption 2.}
For every $\ell,\sigma$, and $\xi_\ell$, the fixed-point equation
$u_\ell=\Phi_\sigma(C_{\ell,\sigma}\xi_\ell+D_{\ell,\sigma}u_\ell)$ has a
unique solution.  A sufficient condition is that $\Phi_\sigma$ is globally
$L_\sigma$-Lipschitz and
$L_\sigma\|D_{\ell,\sigma}\|_2<1$ for both realizations.  With
$D_{\ell,\sigma}=0$, single-valuedness suffices.  The exact-transfer results do
not require convexity.  Section~\ref{sec:robust} states the sector conditions
used for the closed-loop bounds.

During handoff, the optimizer realization is the controlled system: its
registers form $\xi_\ell$, $\Phi_\sigma$ closes the oracle loop, and $y_\ell$
is the output to be preserved.  Cached replies and delays are part of
$\xi_\ell$.  After $r$ reset rounds, the target resumes at the same phase and
sample.  A \emph{phase-blind} interface receives no phase label; phase-aware
interfaces are used only for comparison.

At phase $\sigma$, write the source state as
$\xi_a=E_{a,\sigma}\theta$, where
$E_{a,\sigma}\in\R^{n_a\times n_\theta}$ and
$\theta\in\mathcal X_\sigma\subseteq\R^{n_\theta}$.  The subspace
$\mathcal X_\sigma$ contains the compatibility invariants; a common padded
coordinate system represents absent phase-dependent registers.  Partition
$\xi_b=\operatorname{col}(\xi_{b,1},\ldots,\xi_{b,N_b})$, where
$\xi_{b,i}\in\R^{n_{b,i}}$ and $\sum_i n_{b,i}=n_b$, and let
$R_i\in\R^{n_{b,i}\times n_b}$ extract target block $i$.  Let
$o_b(i)\in V$ be its fixed owner.  After
$r\in\mathbb Z_{\geq0}$ synchronous rounds, the fixed linear readout
$\mathsf V_{i,r}\in\R^{d_{i,r}\times n_\theta}$, acting on the common padded
coordinates, contains all source-state coordinates available to $o_b(i)$.
Phase dependence enters through $\mathcal X_\sigma$, not through a
phase-dependent readout.  This is the LOCAL communication model
\cite{naor1995local}.  All modeled target blocks are writable.  A
deterministic handoff has the form
\begin{equation}
 \widehat\xi_{b,i}=\psi_i(\mathsf V_{i,r}\theta),
 \qquad i=1,\ldots,N_b,
 \label{eq:handoff-map}
\end{equation}
where $\psi_i$ is independent of $\sigma$ and receives no external phase tag;
the numerical view itself may identify the phase.  Phase blindness constrains
only the reset decoder: the scheduler retains the phase and resumes the target
at that phase.  No source-dependent target state is maintained in the
background unless stated.

For a linear interface, $\widehat\xi_b=K\theta$, where each block row of $K$
uses only its owner's view.  Thus $K$ is an offline-designed, structured
jump-feedback gain evaluated from the current state: after $r$ rounds owner
$o_b(i)$ applies one matrix--vector product.  Neither update law changes.

\begin{definition}
A target state is $J$-step exact if every admissible common oracle-reply
continuation produces the uninterrupted source outputs at
$0,\ldots,J-1$.  The admissible zero-reply sequence isolates the free response.
Exactness for all future times need not recover the full hidden source state.
\end{definition}

\noindent\emph{Two elementary obstructions.}
On the zero-indexed path $P_8$, let $B\in\R^{8\times7}$ have one incidence
column per left-to-right edge, with signs $+1$ at its left endpoint and $-1$
at its right.  With $\one$ the all-ones vector and
$\one^\perp:=\{v:\one^\top v=0\}$, let a node correction
$p\in\one^\perp$ be held coordinatewise without summaries, and let
$q\in\R^7$ be the edge state.
Then $Bq=p$ has the unique solution
\[
 q_i=\sum_{j=0}^{i}p_j,\qquad i=0,\ldots,6 .
\]
For the central edge $e_3=\{3,4\}$, compare $p=0$ with
$p'=\mathbf e_0-\mathbf e_7$.  After two rounds, either endpoint owner has the
same view in the two cases, but the required values are $q_3=0$ and $q'_3=1$.
Thus two rounds cannot be exact.  In three rounds, node $3$ can form the left
prefix, or node $4$ the balanced right suffix; all other edges need no more.
Hence the exact radius is three.

\subsection{Conditions for exact handoff}
\label{sec:general}

For each phase $\sigma$, let
$\mathcal O_{\ell,\sigma,J}\in\R^{Jn_y\times n_\ell}$ map realization
$\ell$'s initial state to its first $J$ free-response outputs.  A $J$-step
result also requires equality of the two realizations' Markov blocks from
$(u_0,\ldots,u_{J-1})$ to those outputs.  An
infinite-horizon result requires equality at every future lag from every
starting phase.  Because the lifted periodic realizations are finite
dimensional, Cayley--Hamilton reduces this all-lag condition to finitely many
checks.  Let $k_\sigma=\dim\mathcal X_\sigma$ and let
$U_\sigma\in\R^{n_\theta\times k_\sigma}$ have orthonormal columns spanning
$\mathcal X_\sigma$.  Assuming that the forced responses match, the maps
$T\in\R^{n_b\times n_\theta}$ matching the free response at phase $\sigma$
form the affine set
\begin{equation}
 \mathcal F_{\sigma,J}:=
 \left\{T:
 \mathcal O_{b,\sigma,J}TU_\sigma
 =\mathcal O_{a,\sigma,J}E_{a,\sigma}U_\sigma\right\}.
 \label{eq:matching-equation}
\end{equation}
For one declared phase, abbreviate
$\mathcal O_{\ell,J}:=\mathcal O_{\ell,\sigma,J}$ and, when feasible, work in the restricted
source coordinates $S:=TU_\sigma$.  The family
specializes to
\begin{equation}
 S=S_{0,J}+N_{b,J}Z,
 \label{eq:affine-family}
\end{equation}
where $S_{0,J}\in\R^{n_b\times k_\sigma}$ is one solution, the
$\nu_J$ columns of $N_{b,J}\in\R^{n_b\times\nu_J}$ span
$\ker\mathcal O_{b,J}$, and $Z\in\R^{\nu_J\times k_\sigma}$ is free.  Equation
\eqref{eq:affine-family} gives all centralized matching maps.  A valid handoff
must choose one map that satisfies \eqref{eq:matching-equation} at every phase
and can be computed by the declared owners.
For $S\in\R^{n_b\times k_\sigma}$, define $\hop_\sigma(S)$ as the smallest
$r\in\mathbb Z_{\geq0}$ for which matrices $\Delta_i$ satisfy
\[
 R_iS=\Delta_i\mathsf V_{i,r}U_\sigma,\qquad i=1,\ldots,N_b,
\]
and set $\hop_\sigma(S)=\infty$ if none exists.

Let $\mathcal X_\Sigma=\operatorname{span}_{\sigma\in\Sigma}
\mathcal X_\sigma$, put $k_\Sigma=\dim\mathcal X_\Sigma$, let
$U_\Sigma\in\R^{n_\theta\times k_\Sigma}$ be an orthonormal basis matrix.  A map $T$ belongs
to $\mathcal K_r$ if each owner can compute its target block from its
$r$-round view using a linear decoder $\Delta_i$:
\begin{equation}
 R_iTU_\Sigma=\Delta_i\mathsf V_{i,r}U_\Sigma,
 \qquad i=1,\ldots,N_b .
 \label{eq:common-local-decoder}
\end{equation}
Here $\Delta_i\in\R^{n_{b,i}\times d_{i,r}}$.
The same $\Delta_i$ must work at every phase.  For a linear map $A$, write
$\ker_{\mathcal X}A:=\{\theta\in\mathcal X:A\theta=0\}$.  Equation
\eqref{eq:common-local-decoder} characterizes linear decoders.  A nonlinear
decoder may exploit the geometry of
$\bigcup_\sigma\mathcal X_\sigma$.  The condition below is therefore
sufficient, but not necessary, for ruling out all deterministic phase-blind
protocols.
For a fixed $T$, \eqref{eq:common-local-decoder} is equivalent to
\begin{equation}
 \ker_{\mathcal X_\Sigma}\mathsf V_{i,r}
 \subseteq\ker_{\mathcal X_\Sigma}(R_iT),
 \qquad i=1,\ldots,N_b .
 \label{eq:kernel-locality}
\end{equation}
For $\theta\in\mathcal X_\sigma$, define the set of matching target states
\[
 \mathfrak F_{\sigma,J}(\theta):=
 \{\zeta\in\R^{n_b}:\mathcal O_{b,\sigma,J}\zeta
 =\mathcal O_{a,\sigma,J}E_{a,\sigma}\theta\},
\]
and, for $\mathcal S\subseteq\R^{n_b}$, put
$R_i\mathcal S:=\{R_i\zeta:\zeta\in\mathcal S\}$.

Here $\mathcal O$ maps state to output, $\mathcal F_{\sigma,J}$ enforces
phase matching, and $\mathcal K_r$ enforces locality.  The next theorem asks
whether one map lies in $\mathcal K_r$ and every $\mathcal F_{\sigma,J}$.

\begin{theorem}
\label{thm:local-synthesis}
Suppose that, for every $\sigma\in\Sigma$, the source and target have the same
$J$-step lifted Markov operator from $(u_0,\ldots,u_{J-1})$ to their first $J$
outputs.  A phase-blind exact linear handoff
represented by one map at all phases exists in $r$ neighbor rounds if and only if
\begin{equation}
 \mathcal K_r\cap\bigcap_{\sigma\in\Sigma}
 \mathcal F_{\sigma,J}\ne\varnothing.
 \label{eq:phase-local-intersection}
\end{equation}
No deterministic phase-blind $r$-round protocol is exact if there are
$i$, $\sigma,\sigma'\in\Sigma$, $\theta\in\mathcal X_\sigma$, and
$\theta'\in\mathcal X_{\sigma'}$ such that
\begin{equation}
 \mathsf V_{i,r}\theta=\mathsf V_{i,r}\theta',
 \qquad
 R_i\mathfrak F_{\sigma,J}(\theta)
 \cap R_i\mathfrak F_{\sigma',J}(\theta')=\varnothing.
 \label{eq:two-world-phase}
\end{equation}
\end{theorem}

\begin{remark}
Exact linear transfer must satisfy both behavior matching and local
computability.  The indistinguishability claim also rules out nonlinear resets
when one owner view requires disjoint target values.  Section~\ref{sec:gt}
makes these tests concrete for gradient tracking.
\end{remark}

\begin{proof}
Behavior matching follows because the forced terms cancel.  For
$\theta=U_\sigma\vartheta$,
\[
 \Delta Y_{\sigma,J}=
 (\mathcal O_{b,\sigma,J}T-
  \mathcal O_{a,\sigma,J}E_{a,\sigma})U_\sigma\vartheta .
\]
Thus
\[
 \Delta Y_{\sigma,J}=0\quad
 \forall(\sigma,\vartheta)
 \ \Longleftrightarrow\
 T\in\bigcap_{\sigma\in\Sigma}\mathcal F_{\sigma,J}.
\]
For locality, fix $i$ and put
\[
 L_i:=\mathsf V_{i,r}U_\Sigma,\qquad F_i:=R_iTU_\Sigma .
\]
Here $L_i^\dagger$ is the Moore--Penrose pseudoinverse of $L_i$.
\begin{align*}
 \ker L_i\subseteq\ker F_i
 &\Longleftrightarrow
 F_i(I-L_i^\dagger L_i)=0\\
 &\Longleftrightarrow
 F_i=(F_iL_i^\dagger)L_i .
\end{align*}
Thus \eqref{eq:kernel-locality} is equivalent to
\eqref{eq:common-local-decoder}, with $\Delta_i=F_iL_i^\dagger$, and
the intersection is nonempty exactly when some $T,\{\Delta_i\}$ satisfy
\begin{align*}
 \mathcal O_{b,\sigma,J}TU_\sigma
 &=\mathcal O_{a,\sigma,J}E_{a,\sigma}U_\sigma,
 &&\sigma\in\Sigma,\\
 R_iTU_\Sigma&=\Delta_i\mathsf V_{i,r}U_\Sigma,
 &&i=1,\ldots,N_b .
\end{align*}

For infinite-horizon matching, let
$P_\Sigma=|\Sigma|$ and let $\sigma^{(j)}$ be the phase reached after $j$
successors.  On
$z=\operatorname{col}(\xi_b,\xi_a)$ define
\[
 A_{\Delta,\tau}:=\diag(A_{b,\tau},A_{a,\tau}),\qquad
 C_{\Delta,\tau}:=[\,C_{b,\tau}\;\;-C_{a,\tau}\,].
\]
For each starting phase $\sigma$, form the one-period pair
\[
 \mathcal A_{\Delta,\sigma}^{[0]}=I,\qquad
 \mathcal A_{\Delta,\sigma}^{[j]}
 =A_{\Delta,\sigma^{(j-1)}}\cdots A_{\Delta,\sigma}\quad(j\geq1),
\]
\begin{align*}
 \bar A_{\Delta,\sigma}&=\mathcal A_{\Delta,\sigma}^{[P_\Sigma]},\\
 \bar C_{\Delta,\sigma}
 &=\operatorname{col}_{j=0}^{P_\Sigma-1}
 \left(C_{\Delta,\sigma^{(j)}}
 \mathcal A_{\Delta,\sigma}^{[j]}\right).
\end{align*}
With $n_\Delta=n_a+n_b$, put
\[
 \mathcal N_{\sigma,k}:=\bigcap_{j=0}^{k-1}
 \ker(\bar C_{\Delta,\sigma}\bar A_{\Delta,\sigma}^{\,j}).
\]
This chain stabilizes at an observability index
$\iota_\sigma\leq n_\Delta$.  Equality
$\mathcal N_{\sigma,\iota_\sigma}=\mathcal N_{\sigma,\iota_\sigma+1}$ implies
$\bar A_{\Delta,\sigma}\mathcal N_{\sigma,\iota_\sigma}
\subseteq\mathcal N_{\sigma,\iota_\sigma}$, so every later zero-output
relation follows.  With $\iota_\star=\max_\sigma\iota_\sigma$, matching the
first $P_\Sigma\iota_\star$ free-response samples at every starting phase is
therefore equivalent to infinite-horizon matching.  For the forced response,
equality of the lifted direct terms and Markov parameters through lag
$n_\Delta-1$ extends to every lag by Cayley--Hamilton.

For phase ambiguity, under \eqref{eq:two-world-phase}, let
$v=\mathsf V_{i,r}\theta=\mathsf V_{i,r}\theta'$.  Determinism and
phase blindness give one initialized target block $b_i=\psi_i(v)$.  Exactness would
require
\[
 b_i\in R_i\mathfrak F_{\sigma,J}(\theta)
 \cap R_i\mathfrak F_{\sigma',J}(\theta'),
\]
contradicting \eqref{eq:two-world-phase}.  For any common reply vector, the
output difference is the sum of the free-response difference and the
difference of the two Markov operators.  Both terms vanish; well posedness and
induction therefore give identical oracle replies and outputs in closed loop.
\end{proof}

\begin{example}
Let $\Sigma=\{0,1\}$, $J=1$, $\mathcal X_0=\mathcal X_1=\R^2$, and
$E_{a,0}=E_{a,1}=U_0=U_1=I_2$.  One owner sees $\theta=(x,g)$, so
$\mathsf V_{1,0}=I_2$ and $\mathcal K_0=\R^{1\times2}$.  Let the scalar target
state $b$ also be its output.  Let both one-step lifted Markov operators be
zero, and set
$\mathcal O_{b,0,1}=\mathcal O_{b,1,1}=[1]$,
$\mathcal O_{a,0,1}=[\,1\;\;0\,]$, and
$\mathcal O_{a,1,1}=[\,1\;\;-1\,]$.  For
$T=[\,t_x\;\;t_g\,]$, the target must store $b=x$ at phase $0$ and $b=x-g$ at
phase $1$; \eqref{eq:matching-equation} gives
\[
 \mathcal F_{0,1}=\{[\,1\;\;0\,]\},\qquad
 \mathcal F_{1,1}=\{[\,1\;\;-1\,]\}.
\]
Thus each phase admits an exact reset, but
$\mathcal K_0\cap\mathcal F_{0,1}\cap\mathcal F_{1,1}=\varnothing$.  At
$\theta=(0,1)$, the required states are
$\mathfrak F_{0,1}(\theta)=\{0\}$ and
$\mathfrak F_{1,1}(\theta)=\{-1\}$, so
\eqref{eq:two-world-phase} also rules out a nonlinear deterministic reset.
With a declared phase, choose $T=[\,1\;\;0\,]$ at phase $0$ or
$T=[\,1\;\;-1\,]$ at phase $1$; since $\mathsf V_{1,0}=I_2$, zero rounds
suffice.
\end{example}

\section{Communication Requirements for Gradient Tracking}
\label{sec:gt}

\subsection{Node-state and edge-state realizations}

The node- and edge-state trackers are single-phase instances of
\eqref{eq:shell-a}--\eqref{eq:oracle}, with
$\xi_a=\operatorname{col}(x,p)$, $\xi_b=\operatorname{col}(x,q)$, $y=x$, and
$u=g=\Phi(x)=\operatorname{col}_i\nabla f_i(x_i)$.  Thus $D_a=D_b=0$ and
$\Phi$ closes the oracle loop.  The handoff preserves $x$ and replaces $p$ by
$q$; preserving $x$ also preserves the current reply $\Phi(x)$.

Put $n=|V|$ and $m_E=|\mathcal E|$.  For one scalar decision coordinate,
$x,g,p\in\R^n$ are node indexed and $q\in\R^{m_E}$ is edge indexed; all
equations extend coordinatewise to vector decisions.  Let
$B\in\R^{n\times m_E}$ be an oriented incidence matrix,
$H=\diag(\omega_e:e\in\mathcal E)\succ0$, and
$W=I_n-BHB^\top$.  Put $L=BHB^\top$, and fix a stepsize $\alpha>0$.  Both
realizations use the current oracle reply
$g_i=\nabla f_i(x_i)$ at node $i$; after the update,
$g_i^+=\nabla f_i(x_i^+)$.
Here $\operatorname{dist}(u,v)$ is graph distance,
$\calN_r(v):=\{u\in V:\operatorname{dist}(u,v)\leq r\}$,
$\rad(G):=\min_{u\in V}\max_{v\in V}\operatorname{dist}(u,v)$, and
$\diam(G):=\max_{u,v\in V}\operatorname{dist}(u,v)$.

The \emph{node-state realization} also stores $p_i$ at node $i$:
\begin{align}
 x^+&=Wx-\alpha(g+p),\label{eq:node-x}\\
 p^+&=p-L(g+p),\label{eq:node-p}
\end{align}
Writing $s:=g+p$, the state $p=s-g$ is persistent tracker memory, and $p=0$
corresponds to $s=g$.  The \emph{edge-state realization} replaces $p$ by
algorithmic edge memories $q_e$:
\begin{align}
 x^+&=Wx-\alpha(g+Bq),\label{eq:edge-x}\\
 q^+&=q-HB^\top(g+Bq).\label{eq:edge-q}
\end{align}
Orientation fixes the sign of $q_e$; an ownership map
$o:\mathcal E\to V$, with $o(e)$ an endpoint of $e$, selects its writable
owner.  The term $(Bq)_i$ is the signed incident sum at node
$i$, and $[B^\top(g+Bq)]_e$ is an endpoint difference, so one neighbor exchange
updates $q_e$.

With $s=g+p$, \eqref{eq:node-p} gives
\[
 s^+=g^++p-L(g+p)=Ws+g^+-g .
\]
Let $(x_k^n,p_k)$ and $(x_k^e,q_k)$ denote the node- and edge-state
executions.  If $x_k^n=x_k^e$ and $p_k=Bq_k$, then $g_k^n=g_k^e=:g_k$ and
\begin{align}
 x_{k+1}^e-x_{k+1}^n
 &=W(x_k^e-x_k^n)-\alpha(Bq_k-p_k)=0,\notag\\
 Bq_{k+1}-p_{k+1}
 &=(I_n-L)(Bq_k-p_k)=0.
 \label{eq:node-edge-invariance}
\end{align}
Induction then gives identical future queries for any oracle.
Moreover, $\one^\top p^+=\one^\top p$, and
\[
 \range B=\one^\perp,\qquad
 \{q:Bq=p\}=B^\dagger p+\ker B .
\]
Therefore a node-to-edge reset must satisfy $Bq=p$; choosing $q=0$ changes the
next query by $\alpha p$.  A lift exists iff $p\in\one^\perp$; it is unique on
a tree and is determined up to a cycle flow otherwise.  We admit every
$p\in\one^\perp$, consistent with $\one^\top p=0$ under $p_0=0$.  In the
communication lower bounds, $p_i$ is initially available only at node $i$;
the common $x$ and $g$ registers carry no encoding of remote coordinates of
$p$.

\subsubsection{Communication rounds and stored summaries}

Each edge coordinate is stored at one endpoint, and each source coordinate
$p_i$ starts at node $i$.  For a tree $\mathcal T=(V,\mathcal E)$ and
$e=\{u,v\}$, let $\mathcal T_{u|e}$ be the component of
$\mathcal T-e$ containing $u$ and
$h_{u|e}:=\max_{a\in\mathcal T_{u|e}}\operatorname{dist}(u,a)$.
Let $P_n$ denote the path with vertices $0,\ldots,n-1$ and edges
$e_i=\{i,i+1\}$, $0\leq i\leq n-2$, and put
$(a)_+:=\max\{a,0\}$.  For $d\in\mathbb Z_{\geq0}$, let
$\mu_{\rm mem}(P_n,d)$ be the minimum number of additional scalar linear
summaries stored per decision coordinate, with one selectable endpoint owner
per edge and $d$ neighbor rounds while optimization is paused.  Write $r_e^*$
for the least rounds needed by
edge $e$ and $r_{\mathcal T}^*:=\max_{e\in\mathcal E}r_e^*$.
A stored scalar is an arbitrary linear functional
$s_\ell=a_\ell^\top p$ held at one node $c_\ell$ immediately before the
switch.  Each stored copy is charged once, may be forwarded during the frozen
rounds, and can influence only owners in $\calN_d(c_\ell)$.  Placements and
owners are fixed offline, $p$ ranges over all of $\one^\perp$, and no other
register contains remote information about $p$; decoding may be nonlinear.
For a selector defined on $\one^\perp$, $\hop(R)$ is the least $r$ for which,
for every edge $e$, a row supported on $\calN_r(o(e))$ represents
$\mathbf e_e^\top Rp$ for every balanced $p$.

Exact transfer now means locally reconstructing $q$ with $Bq=p$.  The next
result gives the communication and memory it requires.

\begin{theorem}
\label{thm:radius-lower}
\textup{(a)} Every linear selector $q=Rp$,
$R\in\R^{m_E\times n}$, satisfying $BRp=p$ on
$\one^\perp$ obeys
\begin{equation}
 \hop(R)\geq \rad(G)-1.
 \label{eq:radius-lower}
\end{equation}

\textup{(b)}
On a tree with selectable endpoint ownership and no stored summaries,
\begin{equation}
 r_e^*=\min\{h_{u|e},h_{v|e}\},\qquad
 r_{\mathcal T}^*=\left\lfloor\frac{\diam(\mathcal T)-1}{2}\right\rfloor.
 \label{eq:tree-latency}
\end{equation}

\textup{(c)}
On $P_n$,
\begin{equation}
 \mu_{\rm mem}(P_n,d)
 =\left\lceil\frac{(n-2d-3)_+}{2d+2}\right\rceil.
 \label{eq:path-shadow}
\end{equation}
\end{theorem}

Part (a) is the graph-wide obstruction; (b) gives exact tree latency; and (c)
gives the path memory--round tradeoff, attained by stored prefix flows.  Part
(a) also covers the stated graph-local $L^2$ selectors, while (b)--(c) allow
deterministic nonlinear decoding.

\begin{proof}
For part (a), put $P_\perp=I_n-\one\one^\top/n$ and $r=\hop(R)$.  For every edge $e$,
local computability on $\one^\perp$ gives a row $\rho_e^\top$, supported on
$\calN_r(o(e))$, such that
\[
 \mathbf e_e^\top RP_\perp=\rho_e^\top P_\perp .
\]
Stacking these rows gives
$\widetilde RP_\perp=RP_\perp$ and
$B\widetilde RP_\perp=P_\perp$.  We may replace $R$ by the equivalent local
representative $\widetilde R$ and assume
$R_{ev}=0$ whenever $v\notin\calN_r(o(e))$.  Now
\begin{align}
 (BR-I_n)P_\perp=0
 &\ \Longrightarrow\ BR=I_n+\zeta_R\one^\top,\notag\\
 0=\one^\top BR
 &=(1+\one^\top\zeta_R)\one^\top .
 \label{eq:BR-affine-main}
\end{align}
If $r\leq\rad(G)-2$, then for every $u$ there is a $v$ with
$\operatorname{dist}(u,v)\geq r+2$.  For each $e$ incident to $u$,
\[
 \operatorname{dist}(o(e),v)\geq
 \operatorname{dist}(u,v)-1\geq r+1,
 \qquad R_{ev}=0 ,
\]
and hence $(BR)_{uv}=\sum_{e}B_{ue}R_{ev}=0$.  Because $u\ne v$,
\eqref{eq:BR-affine-main} gives $(\zeta_R)_u=0$ for every $u$, whereas the
second identity in \eqref{eq:BR-affine-main} gives
$\one^\top\zeta_R=-1$, a contradiction.

For the $L^2$ extension of part (a), let $\Pi_1$ be the
orthogonal projection in $L^2$ onto the first Gaussian chaos generated by
$p$.  If $q_e$ is measurable with respect to
$p|_S$, $S=\calN_r(o(e))$, write
$p=\mathbb E[p\mid p|_S]+r_S$.  The Gaussian residual $r_S$ is independent
of $p|_S$, so $\mathbb E[q_er_S]=0$.  Therefore
$\Pi_1q_e=\rho_e^\top p$ for a row supported on that neighborhood, modulo an
irrelevant multiple of $\one^\top$.  Stacking these rows, write
$\Pi_1q=R_1p$.  Linearity of orthogonal projection yields
\[
 BR_1p=B\Pi_1q=\Pi_1(Bq)=\Pi_1p=p\quad\text{in }L^2.
\]
Since the covariance is nonsingular on $\one^\perp$, this $L^2$ identity
implies $BR_1P_\perp=P_\perp$, so part (a) applies.

For part (b), on a tree,
$B^\top\one_{\mathcal T_{u|e}}=\sigma_{u,e}\mathbf e_e$; thus
\begin{equation}
 q_e=\sigma_{u,e}\one_{\mathcal T_{u|e}}^\top p
 =-\sigma_{u,e}\one_{\mathcal T_{v|e}}^\top p,
 \label{eq:tree-cut-main}
\end{equation}
where $\sigma_{u,e}=B_{u,e}\in\{-1,1\}$.  If $u$ owns $e$, the two sums are
available in $h_{u|e}$ and $1+h_{v|e}$ rounds.  Conversely, if
$t<\min\{h_{u|e},1+h_{v|e}\}$, choose
$a\in\mathcal T_{u|e}$ and $b\in\mathcal T_{v|e}$ outside
$\calN_t(u)$ and set $\delta p=\mathbf e_a-\mathbf e_b$.  Then
$\delta p|_{\calN_t(u)}=0$ but
$\one_{\mathcal T_{u|e}}^\top\delta p=1$.  Therefore
\[
 r_e(u)=\min\{h_{u|e},1+h_{v|e}\}.
\]
Similarly,
$r_e(v)=\min\{h_{v|e},1+h_{u|e}\}$, and hence
\[
 r_e^*=\min\{r_e(u),r_e(v)\}
 =\min\{h_{u|e},h_{v|e}\}.
\]
Since
\[
 2r_e^*+1\leq h_{u|e}+h_{v|e}+1\leq\diam(\mathcal T),
\]
$r_{\mathcal T}^*\leq\lfloor(\diam(\mathcal T)-1)/2\rfloor$.  Conversely, if
$a_0,\ldots,a_D$ is a diameter path and
$s=\lfloor(D-1)/2\rfloor$, then $e=\{a_s,a_{s+1}\}$ satisfies
$h_{a_s|e}\geq s$ and $h_{a_{s+1}|e}\geq D-s-1\geq s$, proving the reverse
inequality.

For part (c), orient the zero-indexed $P_n$ from left to right.  Then
\begin{equation}
 q_i=\sum_{j=0}^{i}p_j=-\sum_{j=i+1}^{n-1}p_j.
 \label{eq:path-prefix-main}
\end{equation}
Without stored summaries, $q_i$ can be reconstructed in $d$ rounds iff
$i\leq d$ or $n-i-2\leq d$.  Thus the unresolved-edge set is
\[
 \mathcal H_d=\{d+1,\ldots,n-d-3\},\qquad
 |\mathcal H_d|=(n-2d-3)_+ .
\]
Fix $i\in\mathcal H_d$ and either possible owner $v\in\{i,i+1\}$.
The balanced states $0$ and
$\delta p=\mathbf e_0-\mathbf e_{n-1}$ agree on $\calN_d(v)$, while
\[
 \delta q_i=\sum_{j=0}^{i}\delta p_j=1.
\]
Hence every unresolved edge must be covered by at least one stored scalar that
can reach its selected owner within $d$ rounds.  A scalar stored at node $c$
can reach only owners in $[c-d,c+d]$ and therefore covers at most the
$2d+2$ edges in $\mathcal I(c):=[c-d-1,c+d]$.  If $M$ stored scalars cover
$\mathcal H_d$,
\[
 |\mathcal H_d|\leq\sum_{\ell=1}^M|\mathcal I(c_\ell)|
 \leq M(2d+2),
\]
which proves the lower bound in \eqref{eq:path-shadow}.  For the reverse
bound, partition $\mathcal H_d$ into blocks of at most $2d+2$ edges.  If a
block starts at $a$, set $t=a+d$ and store
$z=q_t=\sum_{j=0}^tp_j$ at node $t+1$.  For $i\leq t$, assign edge $i$ to
owner $i+1$; for $i\geq t+1$, assign it to owner $i$.  Each owner computes
\[
 q_i=
 \begin{cases}
 z-\sum_{j=i+1}^{t}p_j,&i\leq t,\\
 z+\sum_{j=t+1}^{i}p_j,&i\geq t+1.
 \end{cases}
\]
using only values in its $d$-ball.  With $A_t=\{0,\ldots,t\}$ and
$B^\top\one_{A_t}=\mathbf e_t$, the source recursion maintains the summary:
\begin{align*}
 z^+&=\one_{A_t}^\top[p-BHB^\top(g+p)]\\
 &=z-\omega_t[(g_t+p_t)-(g_{t+1}+p_{t+1})].
\end{align*}
\end{proof}

\subsubsection{Equivalent lifts can require different radii}

On the $2\times N_c$ ladder graph $\Lambda_{N_c}$, define the electrical reset map
$K_{\rm el}:=B^\top(BB^\top)^\dagger$, where ${}^\dagger$ denotes the
Moore--Penrose pseudoinverse.  Define $K_{\rm comb}$ by routing each
column's total demand on the top rail, setting the bottom-rail flow to zero,
and balancing each column through its rung.

The two reset maps have the following communication radii.  For every
$N_c\geq3$,
\begin{equation}
 \hop(K_{\rm el})=N_c-1,
 \qquad
 \hop(K_{\rm comb})=\left\lfloor\frac {N_c}2\right\rfloor.
 \label{eq:ladder-radii}
\end{equation}
Moreover, $\lfloor N_c/2\rfloor$ is the minimum possible radius over linear exact lifts
and over the deterministic measurable graph-local $L^2$ selectors in
Theorem~\ref{thm:radius-lower}.

\begin{proof}
Write the vertices as $T_k,B_k$, $1\leq k\leq N_c$, orient both rails toward
increasing $k$, and orient each rung from $T_k$ to $B_k$.  For balanced $p$,
put $s_k=p_{T_k}+p_{B_k}$ and $Q_k=\sum_{j\leq k}s_j$, with
 $Q_0=Q_{N_c}=0$.  Set the top-rail, bottom-rail, and rung flows to
 $Q_k$, $0$, and $-p_{B_k}$, respectively.  Then
\begin{align*}
 (BK_{\rm comb}p)_{B_k}&=p_{B_k},\\
 (BK_{\rm comb}p)_{T_k}&=Q_k-Q_{k-1}-p_{B_k}=p_{T_k}.
\end{align*}
Since $Q_k=\sum_{j\leq k}s_j=-\sum_{j>k}s_j$, closer-side ownership gives
$\hop(K_{\rm comb})\leq\max_k\min\{k,N_c-k\}=\lfloor N_c/2\rfloor$.
On the other hand,
\begin{align*}
 \operatorname{ecc}(T_k)=\operatorname{ecc}(B_k)
 &=\max\{k,N_c-k+1\},\\
 \rad(\Lambda_{N_c})&=\lfloor N_c/2\rfloor+1,
\end{align*}
so Theorem~\ref{thm:radius-lower}(a) proves equality and global optimality.

For $K_{\rm el}$, $BK_{\rm el}p=p$.  With
$\delta p=\mathbf e_{T_{N_c}}-\mathbf e_{B_{N_c}}$ and
 $x=(BB^\top)^\dagger\delta p$, rail symmetry gives
 $x_{T_k}=a_k=-x_{B_k}$ and
\[
 (L_{P_{N_c}}+2I)a=\mathbf e_{N_c}.
\]
Let $A_{P_{N_c}}$ be the adjacency matrix of $P_{N_c}$.  For
$M=L_{P_{N_c}}+2I$, put $D_M=\diag(M)$, so
$M=D_M-A_{P_{N_c}}$.  Then
\[
 M^{-1}=\sum_{t\geq0}(D_M^{-1}A_{P_{N_c}})^tD_M^{-1},
 \qquad a_1=\mathbf e_1^\top M^{-1}\mathbf e_{N_c}>0.
\]
Indeed, $\|D_M^{-1}A_{P_{N_c}}\|_\infty\leq1/2<1$, so the series converges,
and its length-$(N_c-1)$ path term from $1$ to $N_c$ is strictly positive.
Thus $(K_{\rm el}\delta p)_{T_1B_1}=2a_1>0$.  A first-rung owner cannot
distinguish $0$ from $\delta p$ in $N_c-2$ rounds, whereas an
$(N_c-1)$-ball omits at most one source coordinate, recoverable from
$\one^\top p=0$.  Hence $\hop(K_{\rm el})=N_c-1$.  Finally,
$B(K_{\rm el}-K_{\rm comb})p=0$, and the radius gap is
$\lceil N_c/2\rceil-1$.
\end{proof}

\section{Approximate Handoffs and Closed-Loop Error}
\label{sec:robust}

Exact transfer can require graph-scale communication.  We now fix the radius
and design the jump error.  Equation~\eqref{eq:robust} treats static local
reconstruction, Theorem~\ref{thm:closed-loop} propagates the error through
feedback, and the later cut and path results quantify the cost of locality.

Choose orthonormal coordinates on the admissible source space, identify it
with $\R^k$, and suppose one target owner observes
$z=\mathsf V_r\theta\in\R^{d_r}$, where
$\mathsf V_r\in\R^{d_r\times k}$, and must reconstruct $R_o\theta$, with
$R_o\in\R^{n_o\times k}$.  Let
$\mathsf M\in\R^{n_m\times n_o}$ map the target-state error to the
output-error quantity being measured, and normalize the source uncertainty by
$\|\theta\|_2\leq1$.

For one owner, the minimax reconstruction error over all deterministic
decoders $\varphi:\R^{d_r}\to\R^{n_o}$ is
\begin{equation}
 \inf_\varphi\sup_{\|\theta\|_2\leq1}
 \|\mathsf M(R_o\theta-\varphi(\mathsf V_r\theta))\|_2
 =\|\mathsf M R_o(I_k-\mathsf V_r^\dagger\mathsf V_r)\|_2.
 \label{eq:robust}
\end{equation}
Let $P_N=I_k-\mathsf V_r^\dagger\mathsf V_r$, so
\(\range P_N=\ker\mathsf V_r\).  For every unit
\(\delta\in\ker\mathsf V_r\), the triangle inequality gives
\[
 \max_{\varepsilon=\pm1}
 \|\mathsf M(\varepsilon R_o\delta-\varphi(0))\|
 \geq\|\mathsf M R_o\delta\|.
\]
This proves the lower bound in \eqref{eq:robust}; it is attained by
\(\varphi_\star(z)=R_o\mathsf V_r^\dagger z\), since its error is
\(\mathsf M R_oP_N\theta\).

For a Schur LTI output pair $(A_o,C_o)$, take
\(\mathsf M=W_o^{1/2}\), where
\(W_o=\sum_{t\geq0}(A_o^t)^\top C_o^\top C_oA_o^t\).
For several owners, the block-locality constraints are affine, and minimizing
the resulting spectral norm is an SDP.

Equation~\eqref{eq:robust} treats the oracle replies as a common exogenous input
and therefore does not bound closed-loop error.  An approximate reset changes
the query and hence the subsequent oracle replies.  Let
$e\in\R^{n_b}$ be target-state error, $v\in\R^{n_q}$ query error,
$w\in\R^{n_q}$ oracle-reply increment, and $\bar y\in\R^{n_q}$ the
uninterrupted query.  The phase-periodic error dynamics are
\begin{equation}
\begin{aligned}
 e^+&=\mathsf A_\sigma e+\mathsf B_\sigma w,\\
 v&=\mathsf C_\sigma e+\mathsf D_\sigma w,\\
 w&=\Phi_\sigma(\bar y+v)-\Phi_\sigma(\bar y),
\end{aligned}
\label{eq:closed-loop-error}
\end{equation}
where $\mathsf A_\sigma\in\R^{n_b\times n_b}$,
$\mathsf B_\sigma\in\R^{n_b\times n_q}$,
$\mathsf C_\sigma\in\R^{n_q\times n_b}$,
$\mathsf D_\sigma\in\R^{n_q\times n_q}$, and
$\Phi_\sigma:\R^{n_q}\to\R^{n_q}$.  The phase advances after every
micro-round.  The main result assumes the
strictly causal case $\mathsf D_\sigma=0$.  If
$\Phi_\sigma=\nabla f_\sigma$ for
an $m_\sigma$-strongly convex, $L_\sigma$-smooth function, its increments
satisfy
\begin{equation}
 \begin{aligned}
 &\begin{bmatrix}v\\w\end{bmatrix}^{\!\top}
 \Pi_{m_\sigma,L_\sigma}(\Lambda_\sigma)
 \begin{bmatrix}v\\w\end{bmatrix}\geq0,\\[-1mm]
 &\Pi_{m_\sigma,L_\sigma}(\Lambda_\sigma)=
 \begin{bmatrix}
 -2m_\sigma L_\sigma\Lambda_\sigma&
 (m_\sigma+L_\sigma)\Lambda_\sigma\\
 (m_\sigma+L_\sigma)\Lambda_\sigma&-2\Lambda_\sigma
 \end{bmatrix}.
 \end{aligned}
 \label{eq:gradient-iqc}
\end{equation}
For a coupled gradient, define
$\mathfrak L_\sigma=\{\lambda I_{n_q}:\lambda\geq0\}$; for independent
gradient blocks, let $\mathfrak L_\sigma$ be the block-diagonal cone with one
nonnegative scalar multiple of the identity per block.  Only
$\Lambda_\sigma\in\mathfrak L_\sigma$ is used below.  Indeed, with
$g=f-m\|\cdot\|^2/2$ and $a=w-mv$, the function $g$ is convex and
$(L-m)$-smooth.  Cocoercivity gives
\begin{align*}
 a^\top v&\geq\|a\|^2/(L-m),\\
 \begin{bmatrix}v\\w\end{bmatrix}^{\!\top}\Pi_{m,L}(\lambda I)
 \begin{bmatrix}v\\w\end{bmatrix}
 &=2\lambda a^\top((L-m)v-a)\geq0 .
\end{align*}
The case $L=m$ follows from $w=mv$, and summing this inequality over independent
blocks proves the block-diagonal claim.

Henceforth $\mathsf D_\sigma=0$, so $v=\mathsf C_\sigma e$.  For symmetric
$P_\sigma\in\R^{n_b\times n_b}$, define
\begin{equation}
 \begin{aligned}
 \mathcal S_\sigma(P_\sigma,P_{\sigma^+})&=\begin{bmatrix}
 \mathsf A_\sigma^\top P_{\sigma^+}\mathsf A_\sigma-P_\sigma&
 \mathsf A_\sigma^\top P_{\sigma^+}\mathsf B_\sigma\\
 \mathsf B_\sigma^\top P_{\sigma^+}\mathsf A_\sigma&
 \mathsf B_\sigma^\top P_{\sigma^+}\mathsf B_\sigma
 \end{bmatrix},\\
 \mathsf H_\sigma&=\begin{bmatrix}\mathsf C_\sigma&0\\0&I_{n_q}\end{bmatrix}.
 \end{aligned}
 \label{eq:dissipation-blocks}
\end{equation}

Fix an owner assignment and a radius-$r$ information mask.  For the
approximate-reset problem, specialize the earlier $\mathcal K_r$ to the
nonempty closed affine set of maps
$K\in\R^{n_b\times n_\theta}$ satisfying this mask and any declared affine
reset constraints.  With locality alone it is a linear subspace.

\begin{equation}
 \begin{aligned}
  \mathcal D_\sigma(P_\sigma,P_{\sigma^+},\Lambda_\sigma)
  :=\;&\mathcal S_\sigma(P_\sigma,P_{\sigma^+})
  +\begin{bmatrix}\mathsf C_\sigma&0\end{bmatrix}^{\!\top}
   \begin{bmatrix}\mathsf C_\sigma&0\end{bmatrix}\\
 &+\mathsf H_\sigma^\top
 \Pi_{m_\sigma,L_\sigma}(\Lambda_\sigma)\mathsf H_\sigma .
 \end{aligned}
 \label{eq:dissipation-operator}
\end{equation}
For each phase $\sigma$, suppose
\[
 \mathcal T_\sigma=\{T_{0,\sigma}+N_\sigma Z:
 Z\in\R^{\nu_\sigma\times n_\theta}\}
\]
is the infinite-horizon exact matching family on $\mathcal X_\sigma$: for
every $\theta\in\mathcal X_\sigma$ and every $T\in\mathcal T_\sigma$, the
target initialized at $T\theta$ produces the uninterrupted source query
sequence under the common oracle.  Here
$T_{0,\sigma}\in\R^{n_b\times n_\theta}$ is particular,
$N_\sigma\in\R^{n_b\times\nu_\sigma}$, and
$\range N_\sigma$ lies in the target's infinite-horizon behaviorally
unobservable subspace.  With the previously defined $U_\sigma$, set
\[
 E_\sigma(K,Z_\sigma)
 :=(K-T_{0,\sigma}-N_\sigma Z_\sigma)U_\sigma .
\]
For $\theta=U_\sigma\vartheta$, choose
$T_\sigma=T_{0,\sigma}+N_\sigma Z_\sigma$.  Let
$\bar\xi_{b,0}=T_\sigma\theta$ be the exact target reference state and
$\widehat\xi_{b,0}=K\theta$ the implemented reset.  Define
\[
 e_k=\widehat\xi_{b,k}-\bar\xi_{b,k},\quad
 v_k=\widehat y_{b,k}-\bar y_{b,k},\quad
 w_k=\widehat u_{b,k}-\bar u_{b,k}.
\]
Then $e_0=E_\sigma(K,Z_\sigma)\vartheta$.  The analysis variable $Z_\sigma$
selects an equivalent reference; the implemented reset applies the fixed gain
$K$ once at the switch, and $P_\sigma$ bounds the subsequent error.

\begin{theorem}
\label{thm:closed-loop}
Suppose \eqref{eq:closed-loop-error} is well posed,
$\mathsf D_\sigma=0$, and every oracle increment satisfies
\eqref{eq:gradient-iqc} for each
$\Lambda_\sigma\in\mathfrak L_\sigma$.  If $P_\sigma\succeq0$ and
$\Lambda_\sigma\in\mathfrak L_\sigma$ satisfy
\begin{equation}
 \mathcal D_\sigma(P_\sigma,P_{\sigma^+},\Lambda_\sigma)\preceq0,
 \qquad \sigma\in\Sigma,
 \label{eq:handoff-dissipation}
\end{equation}
then, for every admissible oracle and reference and every initial phase
$\sigma_0$,
\begin{equation}
 \sum_{k=0}^{\infty}\|v_k\|_2^2
 \leq e_0^\top P_{\sigma_0}e_0.
 \label{eq:closed-loop-bound}
\end{equation}
For a fixed feasible certificate $\{P_\sigma,\Lambda_\sigma\}$, the smallest
worst-phase bound delivered by \eqref{eq:closed-loop-bound} with one linear
radius-$r$ map shared by all phases is
\begin{equation}
 \gamma_r^{\rm cert}(P):=
 \min_{\substack{K\in\mathcal K_r\\\{Z_\sigma\}}}
 \max_{\sigma\in\Sigma}
 \|P_\sigma^{1/2}E_\sigma(K,Z_\sigma)\|_2 .
 \label{eq:closed-loop-synthesis}
\end{equation}
Let $\mathfrak O_\sigma$ denote the well-posed common-oracle/reference scenarios,
starting at phase $\sigma$, whose increments satisfy
\eqref{eq:gradient-iqc}.  In the following supremum,
$v_k=\widehat y_{b,k}-y_{a,k}$ for
$\theta=U_\sigma\vartheta$ under scenario $\omega$.  If
\[
 \gamma_r^\star:=
 \inf_{K\in\mathcal K_r}\max_{\sigma\in\Sigma}
 \sup_{\substack{\|\vartheta\|\leq1\\
                  \omega\in\mathfrak O_\sigma}}
 \|\{v_k\}_{k\geq0}\|_{\ell_2},
\]
then
$\gamma_r^\star\leq\gamma_r^{\rm cert}(P)$.  Thus the SDP optimizes the
certificate bound; it need not equal the true minimax gain.
\end{theorem}

\begin{remark}
The gain $K$ is jump feedback: it reads the distributed state once and, for
fixed $\{P_\sigma\}$, minimizes the certified worst-phase query energy.  No
post-switch compensator is added.
\end{remark}

\begin{proof}
Let $\sigma_{k+1}=\sigma_k^+$ and put
$\zeta_k=\operatorname{col}(e_k,w_k)$,
$V_\sigma(e)=e^\top P_\sigma e$, and let $s_k^{\rm IQC}\geq0$ denote the
quadratic form in \eqref{eq:gradient-iqc}.  Then
\begin{align*}
 \zeta_k^\top\mathcal S_{\sigma_k}\zeta_k
 &=V_{\sigma_{k+1}}(e_{k+1})-V_{\sigma_k}(e_k),\\
 [\,\mathsf C_{\sigma_k}\ \ 0\,]\zeta_k&=v_k,\qquad
 \mathsf H_{\sigma_k}\zeta_k=\operatorname{col}(v_k,w_k).
\end{align*}
Therefore
\[
 0\geq\zeta_k^\top\mathcal D_{\sigma_k}\zeta_k
 =V_{\sigma_{k+1}}(e_{k+1})-V_{\sigma_k}(e_k)
 +\|v_k\|^2+s_k^{\rm IQC}.
\]
Summation gives
\[
 \sum_{k=0}^{N-1}\|v_k\|^2
 \leq V_{\sigma_0}(e_0)-V_{\sigma_N}(e_N)
 -\sum_{k=0}^{N-1}s_k^{\rm IQC}
 \leq V_{\sigma_0}(e_0).
\]
Let $N\to\infty$ to obtain \eqref{eq:closed-loop-bound}.

For $e_0=E_\sigma(K,Z_\sigma)\vartheta$, $\|\vartheta\|\leq1$,
\[
 \left(\sum_{k\geq0}\|v_k\|^2\right)^{1/2}
 \leq\|P_\sigma^{1/2}E_\sigma(K,Z_\sigma)\|_2 .
\]
Every $T_\sigma$-reference has $\bar y_{b,k}=y_{a,k}$, so the left side is
independent of $Z_\sigma$, and the bound is uniform in $\omega$.
Taking $\sup_{\vartheta,\omega}$, then $\max_\sigma$ and
$\inf_{K,\{Z_\sigma\}}$, proves
$\gamma_r^\star\leq\gamma_r^{\rm cert}(P)$.
Abbreviate $E_\sigma:=E_\sigma(K,Z_\sigma)$.  Introducing the epigraph
variable $\gamma\geq0$, the Schur complement gives
\[
 \|P_\sigma^{1/2}E_\sigma\|_2\leq\gamma
 \quad\Longleftrightarrow\quad
 \begin{bmatrix}
 \gamma I_{n_b}&P_\sigma^{1/2}E_\sigma\\
 E_\sigma^\top P_\sigma^{1/2}&\gamma I_{k_\sigma}
 \end{bmatrix}\succeq0.
\]
For fixed $P_\sigma$, its entries are affine in
$(K,Z_\sigma,\gamma)$; the constraints defining $\mathcal K_r$ are affine.
\end{proof}

Joint optimization of $\{P_\sigma\}$ and the reset map is nonconvex.  For
quadratic oracles, periodic Gramians give the exact output energy.  The LMI uses
the IQC/dissipativity framework of
\cite{lessard2016iqc,seiler2015iqc,han2018dissipativity}, with locality imposed
through $E_\sigma(K,Z_\sigma)$.

\subsection{Cut-based lower bounds}

Theorem~\ref{thm:closed-loop} gives an upper bound; we next lower-bound every
reset with the same radius.  For
the node/edge gradient-tracking pair, the homogeneous quadratic oracle below
gives a linear reset-error system.  Let
$P_\perp=I_n-\one\one^\top/n$, and choose
$Q\in\R^{n\times(n-1)}$ with $Q^\top Q=I_{n-1}$ and
$QQ^\top=P_\perp$.  Let $\bar G_J\in\R^{n\times n}$ be the zero extension to
$\R^n$ of the finite-horizon query-error Gramian on $\one^\perp$.  Then
$\bar G_J=P_\perp\bar G_JP_\perp$,
$\ker\bar G_J=\operatorname{span}\{\one\}$, and
$\sum_{k=1}^{J}\|\delta x_k\|_2^2
=\delta p_0^\top\bar G_J\delta p_0$.  For initial edge state $q_0$ and
source correction $p_0$, the common primal state is retained, so
$\delta x_0=0$; set $\delta p_0:=Bq_0-p_0$, and let $\delta x_k$ be
the resulting query error.  Thus $J=1$ includes the first nonzero
query after the switch, and $\bar G_J$ is positive definite on $\one^\perp$.
For
$\varnothing\subsetneq A\subsetneq V$, put $\bar A:=V\setminus A$, let
$\partial A$ be its crossing edges, and collect their
owners' views as
\begin{equation}
 S_{A,r}=\bigcup_{e\in\partial A}\calN_r(o(e)).
 \label{eq:cut-view}
\end{equation}
Put $\ell_A=|A\setminus S_{A,r}|$, $h_A=|\bar A\setminus S_{A,r}|$, and
$z_A=P_\perp\one_A$, where $\one_A\in\R^n$ is the indicator of $A$.

Let $\mathcal R_r(o)$ contain all deterministic, endpoint-owned reset protocols
that maintain no target state before the switch and run for $r$ rounds under
ownership map $o$.  For
$\mathcal R\in\mathcal R_r(o)$, define
\begin{equation}
 \gamma_{J,r}(o):=
 \inf_{\mathcal R\in\mathcal R_r(o)}
 \sup_{\substack{p\in\one^\perp\\ \|p\|_2\leq1}}
 \left\|\bar G_J^{1/2}\bigl(B\mathcal R(p)-p\bigr)\right\|_2.
 \label{eq:deterministic-reset-gain}
\end{equation}
On $P_n$ we write $\gamma_{n,r,J}(o)$, and we use $J=\infty$ for the full
$\ell_2$ Gramian; the infinite-horizon notation assumes Schur stability on
$\one^\perp$.  During the reset, optimization is paused and message size is
unrestricted, so the terminal state of each edge can depend only on the
$r$-hop source view of its owner.  Conversely, flooding can realize any
dependence with this locality pattern.
For a linear reset $q=Kp$, $K\in\R^{m_E\times n}$, on the balanced
parametrization $p=Q\theta$, $\theta\in\R^{n-1}$, define
\begin{equation}
 \Gamma_J(K):=
 \left\|\bar G_J^{1/2}(BK-I_n)Q\right\|_2.
 \label{eq:linear-reset-gain-general}
\end{equation}

\begin{proposition}
\label{thm:cut-gramian}
Under fixed single-endpoint ownership and with no remote state maintained
before the switch,
the optimal deterministic $r$-round gain
\eqref{eq:deterministic-reset-gain} obeys
\begin{equation}
 \gamma_{J,r}(o)\geq
 \max_{\varnothing\subsetneq A\subsetneq V}
 \frac{\sqrt{\ell_Ah_A/(\ell_A+h_A)}}
 {\sqrt{z_A^\top\bar G_J^\dagger z_A}},
 \label{eq:cut-gramian}
\end{equation}
with a zero numerator when $\ell_A+h_A=0$.
\end{proposition}

\begin{proof}
Fix $A$ and set $S=S_{A,r}$,
$H_A=A\setminus S$, and $H_C=\bar A\setminus S$.  The claim is immediate
when $\ell_Ah_A=0$.  Otherwise define
\[
 \widetilde p_A=
 \frac{h_A}{\ell_A+h_A}\one_{H_A}
 -\frac{\ell_A}{\ell_A+h_A}\one_{H_C},\qquad
 u_A=\sqrt{\frac{\ell_Ah_A}{\ell_A+h_A}} .
\]
\[
 \one^\top\widetilde p_A=0,\qquad
 \|\widetilde p_A\|^2=z_A^\top\widetilde p_A=u_A^2.
\]
Hence $p_A=\widetilde p_A/u_A$ is a unit balanced input, vanishes on $S$,
and $z_A^\top p_A=u_A$.  If $\tau_v^{(t)}(p)$ denotes the transcript at node
$v$ after $t$ rounds, induction gives
\[
 \tau_v^{(t)}(p)=F_{v,t}(p|_{\calN_t(v)})
\]
Hence $p_A$ and $-p_A$ give the same outputs at the owners of all crossing
edges.  Since
$\operatorname{supp}(B^\top\one_A)\subseteq\partial A$,
\[
 \chi:=\one_A^\top B\mathcal R(p_A)
      =\one_A^\top B\mathcal R(-p_A).
\]
For $q_\pm=\mathcal R(\pm p_A)$ and
$\rho_\pm=Bq_\pm\mp p_A$,
\[
 z_A^\top\rho_+=\chi-u_A,\qquad
 z_A^\top\rho_-=\chi+u_A,
\]
so some $\varepsilon\in\{+,-\}$ satisfies
$u_A\leq|z_A^\top\rho_\varepsilon|$.  Both vectors are balanced, and
$\ker\bar G_J=\operatorname{span}\{\one\}$; hence
$z_A,\rho_\varepsilon\in\range\bar G_J$ and
\[
 u_A^2\leq|z_A^\top\rho_\varepsilon|^2
 \leq(z_A^\top\bar G_J^\dagger z_A)
      (\rho_\varepsilon^\top\bar G_J\rho_\varepsilon).
\]
Divide by the positive first factor and maximize over $A$.
\end{proof}

Since $\delta x_1=-\alpha\delta p_0$,
\[
 \rho^\top\bar G_J\rho=\sum_{k=1}^J\|\delta x_k\|^2
 \geq\alpha^2\|\rho\|^2,\qquad \rho\in\one^\perp .
\]
Thus $\bar G_J^\dagger\preceq\alpha^{-2}P_\perp$.
On a $2\times N_{\rm lad}$ ladder with $N_{\rm lad}=2m$, take the central
cut $|A|=|\bar A|=2m$.  Then
\begin{align*}
 \|z_A\|^2&=m,&
 z_A^\top\bar G_J^\dagger z_A&\leq m/\alpha^2,\\
 \frac{\ell_Ah_A}{\ell_A+h_A}&\geq m-r-1.&&
\end{align*}
Proposition~\ref{thm:cut-gramian} therefore gives
\begin{equation}
 \gamma_{J,r}(o)\geq
 \alpha\sqrt{\frac{m-r-1}{m}},\qquad 0\leq r\leq m-2.
 \label{eq:ladder-tolerance}
\end{equation}
This holds for every endpoint map $o$.  Define the minimum tolerance radius
over all endpoint assignments by
$r_{\eps,J}^{\rm opt}:=\min_o\min\{r\in\mathbb Z_{\geq0}:
\gamma_{J,r}(o)\leq\eps\}$.
For fixed $0\leq\eps/\alpha<1$,
\[
 \gamma_{J,r}(o)\leq\eps
 \ \Longrightarrow\
 r\geq m\left(1-(\eps/\alpha)^2\right)-1 .
\]
The exact comb lift has radius at most $m$, so
$r_{\eps,J}^{\rm opt}=\Theta(N_{\rm lad})$.  This scaling does not depend on
the choice of the cycle-flow component.

\subsection{Path limits under finite communication}

The cut bound is graph general; path structure gives sharper rates.  Throughout
this subsection, specialize the path weights to
$H=\eta I_{n-1}$, so $L=\eta BB^\top$ and $W=I_n-\eta BB^\top$.
The primal state is retained at the switch, so $\delta x_0=0$; only the
tracker memory is reset, with $\delta p_0=Bq_0-p_0$.
Put $c=\alpha h$ and take positive
$\alpha,h,\eta$ in the strict Jury regime
\begin{equation}
 0<4\eta<2-\sqrt{2c}.
 \label{eq:jury-regime}
\end{equation}
For homogeneous quadratics $f_i(x)=hx^2/2$, an unscaled Laplacian mode
$\lambda>0$, with $\ell=\eta\lambda$, has reset-error dynamics
\begin{equation}
 A_\ell=\begin{bmatrix}
 1-\ell-\alpha h&-\alpha\\-\ell h&1-\ell
 \end{bmatrix}.
 \label{eq:gt-mode}
\end{equation}
Here the modal state is $e=\operatorname{col}(\delta x,\delta p)$, and
$\mathbf e_1^{(2)},\mathbf e_2^{(2)}$ are the standard basis vectors of
$\R^2$.  Under
\eqref{eq:jury-regime}, $A_\ell$ is Schur for every
$\ell\in(0,4\eta]$.  Its fast pole stays uniformly inside the unit circle,
whereas the slow pole may approach $1$ as $\ell\downarrow0$.  No target edge
state is maintained before the switch.  The notations $\Theta_{\rm GT}$ and
$\asymp_{\rm GT}$ hide
positive constants depending only on $\alpha,h$ and a uniform lower bound on
the strict Jury slack, not on $\eta,n,d$, or $J$; unadorned $\asymp$ denotes
two-sided scalar or Loewner bounds by such uniform constants.
Let $g_J(\ell)^2:=\sum_{k=1}^{J}
|(\mathbf e_1^{(2)})^\top A_\ell^k\mathbf e_2^{(2)}|^2$, so the first
nonzero post-switch query is included.

\paragraph{Finite-horizon modal gain}
Put $s_\ell=\sqrt{c(c+4\ell)}$ and
$\Psi_J(z):=z(1-z^J)/(1-z)$.  The two poles are
\[
 r_s=1-\ell-\frac c2+\frac{s_\ell}{2},\qquad
 r_f=1-\ell-\frac c2-\frac{s_\ell}{2}.
\]
Then
\begin{equation}
 g_J(\ell)^2=\frac{\alpha^2}{s_\ell^2}
 \{\Psi_J(r_s^2)+\Psi_J(r_f^2)-2\Psi_J(r_sr_f)\}.
 \label{eq:finite-modal-exact}
\end{equation}
Moreover, under the preceding stability conditions there are
parameter-dependent constants
$a_-,a_+>0$ such that
\begin{equation}
 \frac{a_-}{h^2}\min\left\{J,\frac{\alpha h}{\ell^2}\right\}
 \leq g_J(\ell)^2\leq
 \frac{a_+}{h^2}\min\left\{J,\frac{\alpha h}{\ell^2}\right\}.
 \label{eq:finite-modal-order}
\end{equation}

\[
 \chi_\ell(z)=(z-r_s)(z-r_f),\qquad r_s-r_f=s_\ell .
\]
Cayley--Hamilton and
$(\mathbf e_1^{(2)})^\top A_\ell\mathbf e_2^{(2)}=-\alpha$ give
\begin{equation}
 (\mathbf e_1^{(2)})^\top A_\ell^k\mathbf e_2^{(2)}
 =-\frac{\alpha}{s_\ell}(r_s^k-r_f^k),\qquad k\geq1.
 \label{eq:modal-power-entry}
\end{equation}
Summing its square gives \eqref{eq:finite-modal-exact}.  Put
\[
 \beta_\ell:=1-r_s=
 \frac{2\ell^2}{c+2\ell+\sqrt{c(c+4\ell)}}.
\]
By continuity, some $\ell_0>0$ and $\rho_f<1$ satisfy, uniformly on
$0<\ell\leq\ell_0$,
\[
 r_s\geq\tfrac12,\quad |r_f/r_s|\leq\rho_f,\quad
 \alpha/s_\ell\asymp h^{-1},\quad
 \beta_\ell\asymp\ell^2/c.
\]
For $k\geq k_0:=\lceil\log(1/2)/\log\rho_f\rceil$,
\[
 |r_s^k-r_f^k|\asymp r_s^k,\qquad
 \sum_{k=1}^Jr_s^{2k}\asymp\min\{J,\beta_\ell^{-1}\},
\]
and hence $g_J(\ell)^2\asymp h^{-2}\min\{J,c/\ell^2\}$.
For $J<2k_0$ use $g_J^2\geq\alpha^2$; on
$\ell\in[\ell_0,4\eta]$ use
$\alpha^2\leq g_J^2\leq g_\infty^2\leq C$.  These estimates prove
\eqref{eq:finite-modal-order} without relying on cancellation between the slow
and fast modes.

\paragraph{Centralized optimum under a norm bound}
Let $0=\lambda_1<\lambda_2\leq\cdots\leq\lambda_n$ be the eigenvalues of
$BB^\top$, and henceforth choose
$Q=[u_2,\ldots,u_n]$ as the correspondingly ordered orthonormal eigenbasis of
$\one^\perp$.  Fix $\kappa\geq0$.  If $\|KQ\|_2\leq\kappa$, the unrestricted
centralized optimum is
\begin{equation}
 \gamma_J^{\rm cent}(\kappa)=
 \max_{2\leq j\leq n}g_J(\eta\lambda_j)
 (1-\kappa\sqrt{\lambda_j})_+.
 \label{eq:gain-frontier}
\end{equation}
It is attained by clipping the singular values of the incidence
pseudoinverse.  Thus $\kappa_\star=1/\sqrt{\lambda_2}$ is necessary and
sufficient for a centralized exact reset.

With $B=Q\Lambda^{1/2}V_B^\top$,
$\Lambda=\diag(\lambda_2,\ldots,\lambda_n)$,
$D_J=\diag_{j\geq2}g_J(\eta\lambda_j)$, and $Z=V_B^\top KQ$,
$\|Z\|\leq\kappa$ and, for $a=j-1$,
\begin{align*}
 \|D_J(\Lambda^{1/2}Z-I)\|_2
 &\geq g_J(\eta\lambda_j)
       |\sqrt{\lambda_j}Z_{aa}-1|\\
 &\geq g_J(\eta\lambda_j)
       (1-\kappa\sqrt{\lambda_j})_+ .
\end{align*}
Taking the maximum proves the lower bound.  Equality holds for
\[
 Z_\star=\diag_{j\geq2}\min\{\kappa,\lambda_j^{-1/2}\},\qquad
 K_\star=V_BZ_\star Q^\top ,
\]
because the residual is diagonal.  Hence $BK_\star Q=Q$ iff
$\kappa\geq\max_{j\geq2}\lambda_j^{-1/2}=\lambda_2^{-1/2}$.
This optimum does not impose locality constraints.  On $P_n$,
$\kappa_\star=n/\pi+o(n)$.  In the uniformly Schur regime,
 \begin{equation}
 g_\infty(\ell)^2:=\lim_{J\to\infty}g_J(\ell)^2=
 \frac{\alpha^2(1+(1-\ell)^2-c)}
 {\ell^2(\ell(2-\ell)+c)((2-\ell)^2-2c)},
 \label{eq:modal-gramian}
\end{equation}
so $g_\infty(\eta\lambda_2)=
\sqrt{\alpha/(2h)}n^2/(\eta\pi^2)+o(n^2)$.

For the rest of this subsection, reindex the path vertices as
$1,\ldots,n$ and its $n-1$ edges as $e_i=\{i,i+1\}$,
$i=1,\ldots,n-1$.  Let $m=\lfloor n/2\rfloor$ and assign each edge to the
endpoint farther from the center:
$o_{\rm out}(e_i)=i$ for $i\leq m$ and $o_{\rm out}(e_i)=i+1$ otherwise.  Let
$\mathcal K_r(o_{\rm out})$ contain the linear edge-reset matrices whose row
for $e_i$ uses only source values in
$\calN_r(o_{\rm out}(e_i))$.

The following infinite-horizon lower bound follows from the radius constraint
alone.  Using
the continuous extension at $\ell=0$, define
\[
 \underline k=\min_{0\leq\ell\leq4\eta}\ell^2g_\infty(\ell)^2,\qquad
 \overline k=\max_{0\leq\ell\leq4\eta}\ell^2g_\infty(\ell)^2.
\]
Both constants are positive and finite.  Define
\[
 G_{\infty,\perp}:=
 Q\diag\!\left(g_\infty(\eta\lambda_2)^2,\ldots,
 g_\infty(\eta\lambda_n)^2\right)Q^\top .
\]
For $H\geq1$, let $T_H\in\R^{H\times H}$ be the tridiagonal matrix with
diagonal $2$ and first off-diagonals $-1$.  For
$T_E:=B^\top B=T_{n-1}$ and
$\mathcal A_\infty:=B^\top G_{\infty,\perp}B$, the thin SVD gives
\begin{align*}
 \mathcal A_\infty
 &=V_B\diag_{j=2}^n
 \bigl(\lambda_jg_\infty(\eta\lambda_j)^2\bigr)V_B^\top,\\
 T_E^{-1}
 &=V_B\diag_{j=2}^n(\lambda_j^{-1})V_B^\top.
\end{align*}
Therefore
\begin{equation}
 \frac{\underline k}{\eta^2}T_E^{-1}
 \preceq\mathcal A_\infty
 \preceq\frac{\overline k}{\eta^2}T_E^{-1}.
 \label{eq:infinite-edge-metric}
\end{equation}
Let $r_\star=\lfloor(n-2)/2\rfloor$.  For
$1\leq d\leq r_\star$, write $r=r_\star-d$.  The optimal deterministic,
endpoint-owned reset with no target state maintained in advance
then satisfies
\begin{equation}
 \gamma_{n,r,\infty}(o_{\rm out})\geq
 \frac{\sqrt{\underline k}}{\eta}
 \max_{1\leq s\leq d}
 \sqrt{\frac{sH_s(H_s+1)(H_s+2)}{24}},
 \label{eq:path-block}
\end{equation}
where $H_s=n-2r-2s-1$.  For even paths, the maximizing $s$ satisfies
$s/d\to1/4$, so the right-hand side equals
$(3\sqrt{\underline k}/(16\eta)+o(1))d^2$.  To prove the bound, use
\[
 (K_{\rm pf}p)_t:=\sum_{j=1}^t p_j,\qquad t=1,\ldots,n-1.
\]
For balanced $p$, $BK_{\rm pf}p=p$.  Now take
\[
 p_s=\frac{\one_{\{1,\ldots,s\}}-
 \one_{\{n-s+1,\ldots,n\}}}{\sqrt{2s}}.
\]
Let
$I_s:=\mathcal I_s^{\rm cen}=\{s+r+1,\ldots,n-s-r-1\}$.
Then $|I_s|=H_s$ and
$\calN_r(o(e))\cap\operatorname{supp}(p_s)=\varnothing$ for every endpoint
owner of every $e\in I_s$.  Let $q_\pm$ be the flows returned for
$\pm p_s$, and set
$q^\star=K_{\rm pf}p_s$, $e_\pm=q_\pm\mp q^\star$.  Equality of the central
transcripts implies
\[
 (e_+-e_-)_{I_s}
 =-2q^\star_{I_s}
 =-\sqrt{2s}\one_{H_s}.
\]
Thus, by the triangle inequality in the $\mathcal A_\infty$ norm and
\eqref{eq:infinite-edge-metric},
\begin{align*}
 \gamma_{n,r,\infty}(o_{\rm out})^2
 &\geq\frac14
 \min_{z_{I_s}=-\sqrt{2s}\one}
 z^\top\mathcal A_\infty z\\
 &\geq\frac{\underline k\,s}{2\eta^2}\,
 \one^\top T_{H_s}^{-1}\one\\
 &=\frac{\underline k}{\eta^2}
 \frac{sH_s(H_s+1)(H_s+2)}{24},
\end{align*}
where
\[
 \one^\top T_H^{-1}\one=\frac{H(H+1)(H+2)}{12}.
\]
Maximizing over $s$ proves \eqref{eq:path-block}.  If $n=2m$, then
$H_s=2(d-s)+1$ and, for $s/d\to x$,
\[
 d^{-4}\frac{sH_s(H_s+1)(H_s+2)}{24}
 \longrightarrow\frac{x(1-x)^3}{3}.
\]
The right-hand side is maximized at $x=1/4$, which gives the constant
$3/16$.

An explicit compensated-prefix reset attains the same order.  Put
$P:=QQ^\top=P_\perp$ and $S_t:=(K_{\rm pf}p)_t$.  Assume
$d\leq n/4$, set
$m=\lfloor n/2\rfloor$ and $r=m-1-d$, and use the exact prefix on edges
$1,\ldots,r$.  On the left affected rows put
\begin{equation}
\begin{aligned}
 q_{r+1}&=S_{r+1}+\sum_{t=1}^dS_t,\\
 q_{r+t+1}&=S_{r+t+1}-S_t,\qquad t=1,\ldots,d .
\end{aligned}
\label{eq:compensated-prefix}
\end{equation}
On the right, let
$d_R=d-1+(n\bmod2)$, $e_R=n-r-1$, and
$S_t^{R}=\sum_{j=n-t+1}^np_j$, and set
\[
\begin{aligned}
 q_{e_R-t}&=S_{e_R-t}+S_t^{R},&t&=1,\ldots,d_R,\\
 q_{e_R}&=S_{e_R}-\sum_{t=1}^{d_R}S_t^{R}.&&
\end{aligned}
\]
Empty sums are zero; for $e>e_R$ write the exact action as $q_e=S_e$, and
later use its balanced suffix identity for the local representative.  For
$t=1,\ldots,d$,
\begin{align*}
 q_{r+t+1}&=S_{r+t+1}-S_t
 =\sum_{j=t+1}^{r+t+1}p_j,\\
 q_{e_R-t}&=S_{e_R-t}+S_t^R
 =-\sum_{j=e_R-t+1}^{n-t}p_j.
\end{align*}
The formulas define an action on $\one^\perp$.  Let
$\widehat K_{\rm cp}$ be its prefix-coordinate representative obtained by
reading every $S_t$ literally.  On balanced inputs,
\begin{align*}
 S_{e_R-t}+S_t^R&=-\sum_{j=e_R-t+1}^{n-t}p_j,\\
 S_{e_R}-\sum_{t=1}^{d_R}S_t^R
 &=-S_{n-e_R}^R-\sum_{t=1}^{d_R}S_t^R,
\end{align*}
and $S_e=-S_{n-e}^R$ for $e>e_R$.  Use these suffix identities on the right
and the displayed local formulas on the left to define a row-sparse
representative $K_{\rm cp}$.  Then
\[
 K_{\rm cp}P=\widehat K_{\rm cp}P,\qquad
 K_{\rm cp}\in\mathcal K_r(o_{\rm out}).
\]
Put $\Delta_q=\widehat K_{\rm cp}-K_{\rm pf}$.  Since only balanced inputs
enter the gain,
$(K_{\rm cp}-K_{\rm pf})P=\Delta_qP$.  For $j=1,\ldots,d$, each nonzero left
column of $\Delta_q$ is
\[
 v_a=a\mathbf e_{r+1}^{(n-1)}
 -\sum_{t=j}^d\mathbf e_{r+t+1}^{(n-1)},\qquad
 a=d-j+1,\qquad \one^\top v_a=0,
\]
where $\mathbf e_i^{(n-1)}$ is the $i$th standard basis vector of
$\R^{n-1}$,
and the right columns are reflected copies.  For every $v\in\R^{n-1}$,
\[
 v^\top T_E^{-1}v
 =\sum_{k=1}^{n-1}\left(\sum_{i=k}^{n-1}v_i\right)^2
 -\frac1n\left(\sum_{i=1}^{n-1}iv_i\right)^2.
\]
At most $d$ suffix sums of $v_a$ are nonzero and each has modulus at most
$a\leq d$, so $v_a^\top T_E^{-1}v_a\leq d^3$.  Since there are at most
$2d$ nonzero columns,
\begin{equation}
 \|T_E^{-1/2}\Delta_qP\|_2^2
 \leq\|T_E^{-1/2}\Delta_q\|_F^2\leq2d^4 .
 \label{eq:compensated-prefix-bound}
\end{equation}
The upper inequality in \eqref{eq:infinite-edge-metric} gives
\[
 \Gamma_\infty(K_{\rm cp})^2
 \leq\frac{\overline k}{\eta^2}
 \|T_E^{-1/2}\Delta_qP\|_2^2
 \leq\frac{2\overline k}{\eta^2}d^4.
\]
If $d>n/4$, then $\lambda_2(P_n)\geq4/n^2$ and the zero reset satisfies
\[
 \Gamma_\infty(0)
 =\max_{j\geq2}g_\infty(\eta\lambda_j)
 \leq\frac{\sqrt{\overline k}}{\eta\lambda_2}
 \leq\frac{4\sqrt{\overline k}}{\eta}d^2.
\]

At a finite observation horizon, the lower-bound scaling changes.  Let
$\Upsilon_J:=\diag(g_J(\eta\lambda_2)^2,\ldots,g_J(\eta\lambda_n)^2)$, and define
$G_{J,\perp}:=Q\Upsilon_JQ^\top=P\bar G_JP$ and
$\mathcal A_J:=B^\top G_{J,\perp}B$.  Thus
$\mathcal A_J\in\R^{(n-1)\times(n-1)}$ is positive definite.  Put
\[
 \mathsf W_J:=\frac{\eta^2}{c}T_E+J^{-1}T_E^{-1}.
\]
For $x=J\lambda$ and $y=c/(\eta^2\lambda)$,
\[
 \tfrac12\min\{x,y\}\leq\frac{xy}{x+y}\leq\min\{x,y\}.
\]
Applying \eqref{eq:finite-modal-order} mode by mode gives
\begin{equation}
 \frac{a_-}{h^2}\mathsf W_J^{-1}
 \preceq\mathcal A_J
 \preceq\frac{2a_+}{h^2}\mathsf W_J^{-1}.
 \label{eq:finite-edge-metric}
\end{equation}
For a consecutive central edge set
$\mathcal I\subseteq\{1,\ldots,n-1\}$ with $|\mathcal I|=H$, one has
$(T_E)_{\mathcal I\mathcal I}=T_H$.  Fixing its error to $a\one_H$, while
relaxing every other edge, gives
\begin{equation}
 \min_{z_{\mathcal I}=a\one_H}z^\top\mathcal A_Jz
 =a^2\one_H^\top
 [(\mathcal A_J^{-1})_{\mathcal I\mathcal I}]^{-1}\one_H.
 \label{eq:block-capacity-identity}
\end{equation}
Assume that the block remains at distance $\Theta(n)$ from both endpoints.
Write $\mathcal I=\{i_0,\ldots,i_0+H-1\}$ and
$\mathsf G_I=(T_E^{-1})_{\mathcal I\mathcal I}$.  The variational inverse
identity gives
\[
 \one^\top\mathsf G_I^{-1}\one
 =\min_{z_{\mathcal I}=\one}z^\top T_Ez
 =\frac1{i_0}+\frac1{n-i_0-H+1}=\Theta(n^{-1}).
\]
Let $E_H:=\one^\top T_H^{-1}\one=H(H+1)(H+2)/12$,
$v=T_H^{-1}\one\geq0$, and
$\mathsf C_I=(\eta^2/c)T_H+J^{-1}\mathsf G_I$.  Since
$\mathsf C_I\succeq(\eta^2/c)T_H$ and
$\mathsf C_I\succeq J^{-1}\mathsf G_I$,
\begin{align*}
 \one^\top\mathsf C_I^{-1}\one
 &\leq C\min\{H^3/\eta^2,J/n\},\\
 \one^\top\mathsf C_I^{-1}\one
 &\geq\frac{(\one^\top v)^2}
 {(\eta^2/c)v^\top T_Hv+J^{-1}v^\top\mathsf G_Iv}\\
 &\geq
 \frac{E_H^2}{(\eta^2/c)E_H+(n/(4J))E_H^2}\\
 &\geq c_0\min\{H^3/\eta^2,J/n\},
\end{align*}
where $c_0>0$ is absolute, $v^\top T_Hv=\one^\top v=E_H$, and
$v^\top\mathsf G_Iv\leq(n/4)E_H^2$.
Equation~\eqref{eq:finite-edge-metric} and principal submatrices give
\begin{equation}
\begin{aligned}
 \frac{h^2}{2a_+}\mathsf C_I
 &\preceq(\mathcal A_J^{-1})_{\mathcal I\mathcal I}
 \preceq\frac{h^2}{a_-}\mathsf C_I,\\
 \frac{a_-}{h^2}\mathsf C_I^{-1}
 &\preceq[(\mathcal A_J^{-1})_{\mathcal I\mathcal I}]^{-1}
 \preceq\frac{2a_+}{h^2}\mathsf C_I^{-1}.
\end{aligned}
 \label{eq:block-capacity-order}
\end{equation}

A single central cut gives the following finite-horizon bound.  Under the
assumptions of \eqref{eq:path-block}, the optimal deterministic $r$-local gain
without pre-maintained target state, with $r=r_\star-d$, satisfies
\begin{equation}
 \gamma_{n,r,J}(o)\geq c_{\rm cut}
 \min\left\{\frac{d^2}{\eta},\sqrt{\frac{dJ}{n}}\right\},
 \label{eq:finite-path-lower}
\end{equation}
for every endpoint ownership map $o$, where $c_{\rm cut}>0$ depends only on
the fixed GT parameters.

For the two locally indistinguishable inputs used in \eqref{eq:path-block}, the
triangle inequality and
\eqref{eq:block-capacity-identity} give
\[
 \gamma_{n,r,J}(o)^2\geq
 \frac{s}{2}\one_{H_s}^\top
 [(\mathcal A_J^{-1})_{\mathcal I_s^{\rm cen}
 \mathcal I_s^{\rm cen}}]^{-1}\one_{H_s}.
\]
Choose $s=\max\{1,\lfloor d/4\rfloor\}$.  Then
$s=\Theta(d)$, $H_s=\Theta(d)$, and the block has endpoint distance
$\Theta(n)$.  Equations \eqref{eq:finite-edge-metric} and
\eqref{eq:block-capacity-order} yield
\[
 \gamma_{n,r,J}(o)^2\geq
 c_{\rm cut}^2\min\{d^4/\eta^2,dJ/n\},
\]
which proves \eqref{eq:finite-path-lower}; the two branches meet at
$J=\Theta(nd^3/\eta^2)$.

The matrix $G_{J,\perp}$ is the balanced homogeneous query Gramian defined
above.  For a linear reset $K$, the projection identity gives
\begin{equation}
\begin{aligned}
 \Gamma_J(K)&=\|G_{J,\perp}^{1/2}(BK-I_n)Q\|_2,\\
 \gamma_{n,r,J}^{\rm lin}(o_{\rm out})
 &=\inf_{K\in\mathcal K_r(o_{\rm out})}\Gamma_J(K).
\end{aligned}
\label{eq:linear-query-gain}
\end{equation}
$\Gamma_\infty(K)$ uses the same definition with $G_{\infty,\perp}$.
This projection is lossless because $(BK-I_n)Q$ has balanced columns.

A locality bound tied to the first post-switch query is sharper at short
horizons.  Write $n=2m$ or $2m+1$,
take $1\leq d\leq m-1$, and set
$L_{m,d}=1+\lceil\log_2(m/d)\rceil$.

\begin{theorem}
\label{thm:dynamic-hardy}
Let $n\in\{2m,2m+1\}$, $1\leq d\leq m-1$, and $r=r_\star-d$.
For every $J\geq1$, every endpoint assignment, and every linear,
endpoint-owned, $r$-local reset $K$ that maintains no target state in advance,
\begin{equation}
 \Gamma_J(K)\geq \frac{C_{\rm H}\sqrt{a_-}}{h}
 \left(\frac{L_{m,d}}{\sqrt J}+\frac{\eta}{\sqrt{cd}}\right)^{-1},
 \label{eq:dynamic-hardy}
\end{equation}
where $C_{\rm H}>0$ is universal.  Under outward ownership $o_{\rm out}$,
\begin{align}
 \gamma_{n,r,J}^{\rm lin}(o_{\rm out})
 &=\Theta_{\rm GT}\!\left(\frac{\sqrt J}{L_{m,d}}\right),
 \label{eq:dynamic-hardy-sharp}
 \\
 \inf_{K\in\mathcal K_{r_\star-d}(o_{\rm out})}
 \Gamma_{\infty}(K)
 &=\Theta_{\rm GT}(d^2/\eta),
 \label{eq:path-theta}
 \\
 \gamma_{n,r_\star-1,J}^{\rm lin}(o_{\rm out})
 &=\Theta_{\rm GT}\!\left(
 \min\left\{\frac{\sqrt J}{1+\log n},\frac{1}{\eta}\right\}\right).
 \label{eq:one-round-frontier}
\end{align}
The first law holds for $1\leq J\leq cdL_{m,d}^2/\eta^2$.  For $d=1$, the
second holds for every $J$: the loss grows with $\sqrt J/(1+\log n)$ before
saturating at order $1/\eta$.
\end{theorem}

\begin{proof}
Put $P=I_n-\one\one^\top/n$,
$A_K=BK$, $E_K=(A_K-I_n)P$, and
$u_K=(A_K-I_n)\one/n$.  Then
\[
 A_K-I_n=E_K+u_K\one^\top,\qquad
 E_K\one=\one^\top E_K=0.
\]
Moreover, $\one^\top u_K=-1$, and endpoint locality implies
\[
 (E_K)_{ij}=-(u_K)_i\qquad (|i-j|>m-d).
\]
Let
\[
 N_d=\lceil\log_2(m/d)\rceil,\quad
 \ell_s=2^sd\ (s<N_d),\quad \ell_{N_d}=m,
\]
\begin{align*}
 I_s&=\{i>d:\ell_s\leq m-i+d<\ell_{s+1}\},
 &&0\leq s<N_d,\\
 I_\star&=\{1,\ldots,d\}.&&
\end{align*}
Let $x_s$ be the normalized indicator of the last $\ell_s$ columns of the
right half.  Then
\begin{equation}
 (E_Kx_s)_{I_s}=-\sqrt{\ell_s}(u_K)_{I_s},\qquad
 |I_s|\leq\ell_s.
 \label{eq:compact-forced-corner}
\end{equation}

For the upper bound, first take $n=2m$ and $d\leq m/4$.  Put
\[
 b=d-1,\quad \beta=m-d,\quad
 \mathcal H=\frac dm+\sum_{t=d}^{m-1}\frac1t,\quad
 \rho=(2\mathcal H)^{-1},
\]
and set $\tau_i=m$ for $i\leq d$, $\tau_i=m-i+d$ otherwise,
and $w_i=\rho/\tau_i$.  Thus
$\one^\top w=1/2$ and $\rho=\Theta(L_{m,d}^{-1})$.  With $J_m$ the reversal
matrix, define
\[
 R_{ij}=w_i\mathbf1_{\{j\geq m-\tau_i+1\}},\qquad S=J_mRJ_m .
\]
After reversing rows and columns, the nonrepeated part of $R/\rho$ is a
submatrix of the discrete Hardy matrix
\[
 \mathsf H_{tj}=t^{-1}\mathbf1_{\{j\leq t\}},\qquad d\leq t\leq m-1.
\]
For $\omega_j=j^{-1/2}$,
\begin{align*}
 \sup_t\omega_t^{-1}\sum_{j\leq t}\frac{\omega_j}{t}&\leq2,\\
 \sup_j\omega_j^{-1}\sum_{t\geq j}\frac{\omega_t}{t}
 &\leq\sup_j\sqrt j\left(j^{-3/2}+
 \int_j^\infty x^{-3/2}\,dx\right)\leq3.
\end{align*}
The weighted Schur test bounds this part by $\sqrt6\,\rho$.  The $d$ repeated
rows form $(\rho/m)\one_d\one_m^\top$ and have norm at most $\rho$.
Consequently,
\[
 R\one=S\one=\rho\one,\qquad
 \|R\|_2=\|S\|_2\leq(1+\sqrt6)\rho .
\]
For $a_S=S^\top\one$, $a_R=R^\top\one$, let
\[
 C_0=\begin{bmatrix}
 -m^{-1}\one a_S^\top&R\\ S&-m^{-1}\one a_R^\top
 \end{bmatrix}.
\]
Then $C_0\one=\one^\top C_0=0$ and $\|C_0\|\leq C\rho$.
To impose the required off-band values in the left diagonal block, let
\begin{align*}
 I_0&=1{:}b,& I_1&=b+1{:}2b,\\
 J_1&=m-2b+1{:}m-b,& J_0&=m-b+1{:}m,
\end{align*}
with empty sets when $b=0$.  For $\mu,\nu=1,\ldots,b$, define
$D^+,D^-\in\R^{b\times b}$ by
\begin{align*}
 D^+_{\mu\nu}
 &=
 \bigl[w_\mu-(C_0)_{\mu,m-b+\nu}\bigr]
 \mathbf1_{\{m-b+\nu-\mu>\beta\}},\\
 D^-_{\mu\nu}
 &=
 \bigl[w_{m-b+\mu}-(C_0)_{m-b+\mu,\nu}\bigr]
 \mathbf1_{\{m-b+\mu-\nu>\beta\}} .
\end{align*}
Set all other entries of $\Delta_L$ to zero and define
\begin{align*}
 \Delta_L[I_0\cup I_1,J_1\cup J_0]
 &=\begin{bmatrix}-D^+&D^+\\D^+&-D^+\end{bmatrix},\\
 \Delta_L[J_1\cup J_0,I_0\cup I_1]
 &=\begin{bmatrix}-D^-&D^-\\D^-&-D^-\end{bmatrix}.
\end{align*}
Since $0\leq(a_S)_j\leq\one^\top w=1/2$ and
$\max_iw_i\leq\rho/d$,
$\|D^\pm\|\leq b(\rho/d+1/(2m))\leq C\rho$.
Hence
\[
 \Delta_L\one=\one^\top\Delta_L=0,\qquad
 \|\Delta_L\|\leq2(\|D^+\|+\|D^-\|)\leq C\rho .
\]
With
\[
 \mathsf C=C_0+\diag(\Delta_L,J_m\Delta_LJ_m),\qquad
 \zeta=-\operatorname{col}(w,J_mw),
\]
consider first the top-right block in local indices.  The global separation
exceeds $\beta=m-d$ exactly when $j\geq i-d+1$, which is precisely the support
of row $i$ of $R$; every such entry equals $w_i=-\zeta_i$.  Reflection gives
the bottom-left block.  Within the left half, the only off-band positions are
$I_0\times J_0$ and $J_0\times I_0$; the $D^+$ and $D^-$ entries set them to
$w_i$, while the other three blocks of each four-cycle remain inside the
band.  The reflected correction handles the right half.  Hence
\[
 \mathsf C\one=\one^\top\mathsf C=0,\quad
 \|\mathsf C\|\leq C\rho,\quad
 \mathsf C_{ij}=-\zeta_i\quad(|i-j|>\beta).
\]
Hence $A_H=I_n+\mathsf C+\zeta\one^\top$ is $\beta$-banded,
$\one^\top A_H=0$, and $(A_H-I_n)P=\mathsf CP$.  Define
\[
 (K_0)_{e,:}=\sum_{i\leq e}(A_H)_{i,:}.
\]
Then $BK_0=A_H$ and $(K_0)_{ej}=0$ outside
$e-\beta+1\leq j\leq e+\beta$.  Bandedness and
$\one^\top A_H=0$ give the two forbidden owner-boundary coefficients
$(K_0)_{e,e+\beta}=(A_H)_{e,e+\beta}$ for $e\leq m$ and
$(K_0)_{e,e-\beta+1}=-(A_H)_{e+1,e-\beta+1}$ for $e>m$.
Each is $O(\rho)$.  Let $D_{\rm ow}\in\R^{(n-1)\times n}$ equal $K_0$ at
precisely these forbidden owner-boundary entries and vanish elsewhere.  Then
$K_H=K_0-D_{\rm ow}\in\mathcal K_{r_\star-d}(o_{\rm out})$,
$\|D_{\rm ow}\|_\infty\leq C\rho$, and
$\|D_{\rm ow}\|_1\leq2C\rho$.  Hence
\[
 \|BD_{\rm ow}P\|
 \leq\|B\|\sqrt{\|D_{\rm ow}\|_1\|D_{\rm ow}\|_\infty}
 \leq C\rho.
\]
Therefore
\begin{equation}
 \|(BK_H-I_n)Q\|
 \leq\|\mathsf CP\|+\|BD_{\rm ow}P\|
 \leq C/L_{m,d}.
 \label{eq:compact-harmonic-upper}
\end{equation}
For $d>m/4$, the zero reset satisfies the same order.

For $n=2m+1$ with $d+1\leq m/4$, merge the two central coordinates by
\[
 \mathsf Mp=(p_1,\ldots,p_{m-1},p_m+p_{m+1},p_{m+2},\ldots,p_{2m+1})^\top
\]
and apply the even construction with deficiency $d+1$.  Let $B_{\rm ev}$ be
the incidence matrix of the $2m$-node path, put
$q':=K_H^{\rm ev}\mathsf Mp$ and $A_{\rm ev}:=B_{\rm ev}K_H^{\rm ev}$.  If
$e'=(A_{\rm ev}-I)\mathsf Mp$, split its central coordinate into two halves
and choose
$q_m=q'_{m-1}+p_m+e'_m/2$, $q_{m+1}=q'_m$.  With
\[
 \mathsf Dz=(z_1,\ldots,z_{m-1},z_m/2,z_m/2,z_{m+1},\ldots,z_{2m})^\top
\]
the resulting map $\widetilde K_{\rm odd}$ satisfies
 \[
 (B\widetilde K_{\rm odd}-I)p
 =\mathsf D(A_{\rm ev}-I)\mathsf Mp,\qquad
 \|\mathsf D\|=1,\quad\|\mathsf M\|=\sqrt2.
\]
Let $r_o=m-1-d$ be the odd target radius and
$r_e=m-d-2=r_o-1$ the even radius.  The preliminary rows are
\begin{align*}
 \widetilde q_e&=q'_e,&&e\leq m-1,\\
 \widetilde q_m&=q'_{m-1}+p_m+e'_m/2,\\
 \widetilde q_e&=q'_{e-1},&&e\geq m+1.
\end{align*}
Because $(A_{\rm ev}\mathsf Mp)_m=q'_m-q'_{m-1}$,
\begin{align*}
 e'_m&=q'_m-q'_{m-1}-p_m-p_{m+1},\\
 \widetilde q_m&=\tfrac12(q'_{m-1}+q'_m+p_m-p_{m+1}).
\end{align*}
Thus row $m$ uses the two adjacent even supports and $p_m,p_{m+1}$, all in
$\calN_{r_o}(m)$.  The merge preserves the other support radii except at
$e=m+1$: its support starts at $m-r_e=d+2$, while the owner ball starts at
$d+3$.  The only possible violation is therefore
$(e,j)=(m+1,d+2)$.  Put
$\delta_o=(\widetilde K_{\rm odd})_{m+1,d+2}$ and
\[
 D_{\rm odd}:=\delta_o
 \mathbf e_{m+1}^{(2m)}(\mathbf e_{d+2}^{(2m+1)})^\top,\qquad
 K_H^{\rm odd}:=\widetilde K_{\rm odd}-D_{\rm odd}.
\]
The even construction also gives
$\max_{i\ne j}|(A_{\rm ev})_{ij}|\leq C/L_{m,d+1}
\leq2C/L_{m,d}$.  Since its column sums vanish and its bandwidth is
$m-d-1$,
\begin{align*}
 \delta_o&=(K_H^{\rm ev})_{m,d+2}
 =-\sum_{i=m+1}^{2m}(A_{\rm ev})_{i,d+2}\\
 &=-(A_{\rm ev})_{m+1,d+2}=O(L_{m,d}^{-1}).
\end{align*}
Therefore
\begin{align*}
 \|(BK_H^{\rm odd}-I)P\|
 &\leq\|\mathsf D(A_{\rm ev}-I)\mathsf MP\|
     +\|BD_{\rm odd}P\|\\
 &\leq C/L_{m,d}.
\end{align*}
For $d+1>m/4$, the zero reset has the same order.  This proves
\eqref{eq:compact-harmonic-upper} for odd paths.

For the lower bound, let $L_P:=BB^\top$.  Modewise inversion of
\eqref{eq:finite-modal-order} gives
\[
 G_{J,\perp}^\dagger\preceq\frac{h^2}{a_-}
 \left(J^{-1}P+\frac{\eta^2}{c}L_P^2\right),\qquad
 \|G_{J,\perp}^{1/2}E_K\|=\Gamma_J(K).
\]
Let $\mu_s=\one_{I_s}^\top u_K$,
$\mu_\star=\one_{I_\star}^\top u_K$, and $y_s=E_Kx_s$.  By
\eqref{eq:compact-forced-corner},
$y_s^\top G_{J,\perp}y_s\leq\Gamma_J(K)^2$ and
\begin{align*}
 \ell_s\mu_s^2
 &=[(P\one_{I_s})^\top y_s]^2\\
 &\leq\Gamma_J(K)^2
 (P\one_{I_s})^\top G_{J,\perp}^\dagger(P\one_{I_s})\\
 &\leq\frac{h^2\Gamma_J(K)^2}{a_-}
 \left(\frac{\ell_s}{J}+\frac{6\eta^2}{c}\right),
\end{align*}
because $\|L_P\one_I\|^2\leq6$ for a path interval.  With
$A=h\Gamma_J(K)/\sqrt{a_-}$,
\begin{align*}
 |\mu_s|\leq A\left(J^{-1/2}
 +\frac{\sqrt6\eta}{\sqrt{c\ell_s}}\right),\\
 |\mu_\star|\leq A\left(\sqrt{\frac d{mJ}}
 +\frac{\sqrt6\eta}{\sqrt{cm}}\right).
\end{align*}
For the second line, take $x_\star$ as the normalized indicator of the right
half.  Then $(E_Kx_\star)_{I_\star}=-\sqrt m\,(u_K)_{I_\star}$ and use
$\|P\one_{I_\star}\|^2\leq d$, $\|L_P\one_{I_\star}\|^2\leq6$.
Define
$I_s^{\rm R}:=\{n+1-i:i\in I_s\}$ and
$I_\star^{\rm R}:=\{n+1-i:i\in I_\star\}$, and put
$\mu_s^{\rm R}=\one_{I_s^{\rm R}}^\top u_K$ and
$\mu_\star^{\rm R}=\one_{I_\star^{\rm R}}^\top u_K$.
The reflected calculation gives
\begin{align*}
 |\mu_s^{\rm R}|\leq A\left(J^{-1/2}
 +\frac{\sqrt6\eta}{\sqrt{c\ell_s}}\right),\\
 |\mu_\star^{\rm R}|\leq A\left(\sqrt{\frac d{mJ}}
 +\frac{\sqrt6\eta}{\sqrt{cm}}\right).
\end{align*}
The sets $I_\star,I_0,\ldots,I_{N_d-1}$ partition the first $m$ rows, and
their reflections partition the last $m$ rows.  Hence, for even $n$,
\[
 |\one^\top u_K|
 \leq|\mu_\star|+|\mu_\star^{\rm R}|
 +\sum_{s=0}^{N_d-1}\left(|\mu_s|+|\mu_s^{\rm R}|\right).
\]
Using $N_d+1=L_{m,d}$,
$\sqrt{d/m}\leq1$, and
$\sum_s\ell_s^{-1/2}\leq
d^{-1/2}(1-2^{-1/2})^{-1}$ gives
\[
 1=|\one^\top u_K|
 \leq CA\left(\frac{L_{m,d}}{\sqrt J}
 +\frac{\eta}{\sqrt{cd}}\right).
\]
For odd $n$, let $i_c=m+1$, take
$x_c=\one_{\{1,\ldots,d\}}/\sqrt d$, and put $y_c=E_Kx_c$.  The $d$ entries
are beyond the locality band, so $(y_c)_{i_c}=-\sqrt d\,(u_K)_{i_c}$.
Since $\one^\top y_c=0$, generalized Cauchy--Schwarz and
$\|L_P\mathbf e_{i_c}\|^2=6$ give
\[
 |(u_K)_{i_c}|
 \leq A\left(\frac1{\sqrt{dJ}}+
 \frac{\sqrt6\,\eta}{\sqrt{cd}}\right).
\]
Including this center-coordinate term gives the same bound with a different
absolute constant.  Rearranging proves \eqref{eq:dynamic-hardy}.

Finally, \eqref{eq:compact-harmonic-upper} and
$\|G_{J,\perp}^{1/2}\|\leq\sqrt{a_+J}/h$ give
$\Gamma_J(K_H)\leq C\sqrt J/L_{m,d}$.
When $J\leq cdL_{m,d}^2/\eta^2$, this and
\eqref{eq:dynamic-hardy} prove \eqref{eq:dynamic-hardy-sharp}.
Taking $s=\Theta(d)$ in \eqref{eq:path-block} and using
\eqref{eq:compensated-prefix-bound} proves \eqref{eq:path-theta}.  Also,
$G_{J,\perp}\preceq G_{\infty,\perp}$ gives
\[
 \gamma_{n,r,J}^{\rm lin}(o_{\rm out})
 \leq C\min\{d^2/\eta,\sqrt J/L_{m,d}\}.
\]
For $d=1$, the right side and \eqref{eq:dynamic-hardy} have the common order
\[
 \left(\frac{L_{m,1}}{\sqrt J}+\frac{\eta}{\sqrt c}\right)^{-1}
 \asymp_{\rm GT}\min\{\sqrt J/L_{m,1},1/\eta\},
\]
which proves \eqref{eq:one-round-frontier}.
\end{proof}
\begin{figure*}[!t]
 \centering
 \begin{minipage}{0.485\textwidth}
  \centering
  \includegraphics[width=\linewidth]{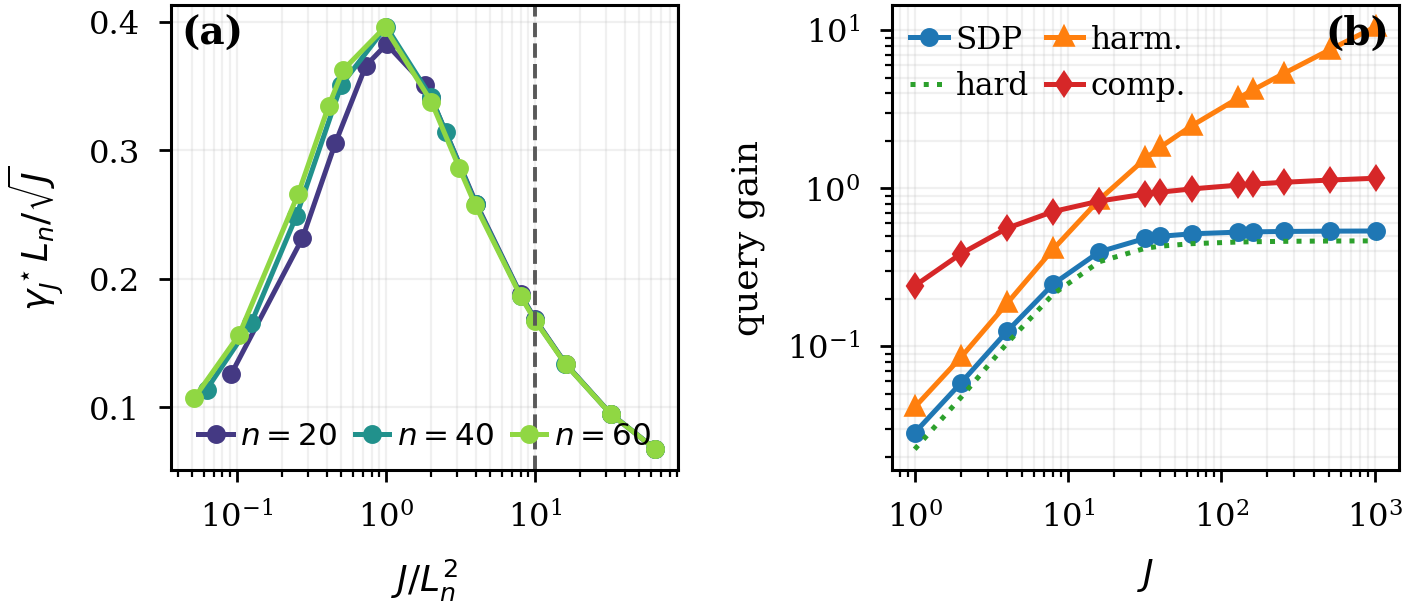}
 \end{minipage}\hfill
 \begin{minipage}{0.485\textwidth}
  \centering
  \includegraphics[width=\linewidth]{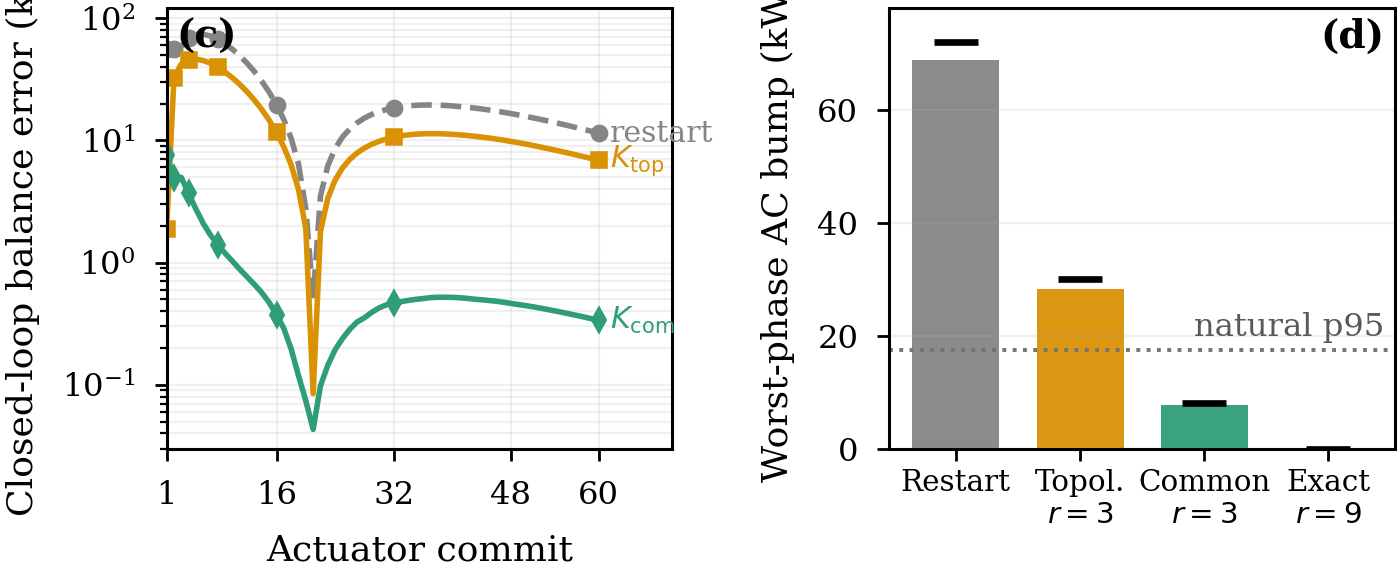}
 \end{minipage}
 \caption{Path and feeder results: (a) normalized $d=1$ frontier; (b) query gain;
 (c) median worst-phase linear command-balance transient; (d) worst-phase AC
 bump (bars: median; ticks: 90th percentile; dotted line: source p95).}
 \label{fig:numerical-results}
\end{figure*}

\paragraph{Phase offsets}
For $p_0=Q\theta$ and period $M$, let $\Gamma^{(M)}_{J,\tau}(K)$ be the induced
norm of $\operatorname{col}_{j=0}^{J-1}\delta x_{\tau+jM}(K,\theta)$ and set
$\Gamma^{(M)}_{J,\rm off}(K)=\max_{1\leq\tau\leq M}
\Gamma^{(M)}_{J,\tau}(K)$.  Partitioning time modulo $M$ gives
\[
 M^{-1/2}\Gamma_{MJ}(K)
 \leq\Gamma^{(M)}_{J,\rm off}(K)\leq\Gamma_{MJ}(K).
\]
For fixed $M$, the corresponding offset-metric versions of
\eqref{eq:path-theta}--\eqref{eq:one-round-frontier} hold up to
$M$-dependent constants, and the exact radius is unchanged.  The finite-horizon
bounds match for $J\lesssim dL_{m,d}^2/\eta^2$ and
$J\gtrsim nd^3/\eta^2$; when $d=1$, they match for every $J$.  The two
intermediate ranges for general $d$ remain open.  Cut bounds cover nonlinear
local decoders, whereas the matching Hardy constructions are linear.

\section{Numerical Studies}
\label{sec:numerics}

The synthetic cases test the structural bounds; the feeder case tests the
closed-loop command-balance transient and its one-commit AC consequence.

\subsection{Synthetic Studies}

On a $2\times20$ ladder, both exact lifts preserve future queries; a
three-round electrical decoder lowers the peak mismatch from $0.7073$ to
$0.1121$.  On a $2\times6$ ladder, all approximate resets use the same
radius-one mask.  A state-fit design has correction gain $0.707$ but future
query gain $7.378$; closed-loop design allows correction gain $2.221$ and
reduces the latter gain to $0.970$.  IQC weighting reduces the sector bound
from $6.725$ to $4.764$.
On $P_{24}$, the cut/SDP values are $0.53870/0.54185$ for $d=1$ and
$7.72/15.06$ for $d=6$, with explicit upper bound $28.63$.
Figure~\ref{fig:numerical-results}(a) shows nearly coincident normalized $d=1$
curves for $n=20,40,60$; in panel (b), one curve grows with $J$ while the
other three level off.

\subsection{Power-Grid Study}

On the radial 33-bus feeder \cite{baran1989feeder}, we switch a quadratic
economic-dispatch dual algorithm from node to edge state.  Nonlinear AC power
flow in pandapower \cite{thurner2018pandapower} evaluates the first post-switch
actuator command.  Here $\delta u=S\delta x$ maps query error to a command
perturbation; this is a plant readout, not a network certificate.  Each sample
has 16 optimizer micro-iterations, and all 120 held-out cases are used.  The
communication and feeder graphs coincide; $q_e$ is optimizer memory, not branch
power.

The radius-three maps have the same owners and support.  $K_{\rm top}$ fits the
lift from each local view; $K_{\rm com}$ propagates the same local jump through
$A_{\rm ED}$ and limits its peak and energy.  Only the jump gain changes.  Let
$B\in\R^{n\times m_E}$ be the feeder incidence, $K\in\R^{m_E\times n}$ a reset,
and $Q\in\R^{n\times(n-1)}$ an orthonormal basis for $\one^\perp$.  Put
$K_{\rm el}=B^\top(BB^\top)^\dagger$ and
$\mathcal V_e(r)=\calN_r(o(e))$.  The topology-only reset is
\begin{equation}
 [K_{\rm top}]_{e,\mathcal V_e(3)}
 =(K_{\rm el})_{e,:}Q(Q_{\mathcal V_e(3),:})^\dagger,\quad
 [K_{\rm top}]_{e,\mathcal V_e(3)^c}=0.
 \label{eq:feeder-topology-reset}
\end{equation}
The exact reset uses the same construction at the smallest exact radius,
$r=9$; restart is $K=0$.

Let $S=\diag(s_i)$, where $s_i>0$ is the query-to-command slope, and put
\[
 A_{\rm ED}:=\begin{bmatrix}W-\alpha S&-\alpha I_n\\-LS&I_n-L\end{bmatrix}.
\]
Let $C_{\rm cmd}=[\,S\ \ 0\,]$, $C_{\rm bal}=\one^\top C_{\rm cmd}$,
$J_Q=\operatorname{col}(0,Q)$, and
$\mathcal A_{\rm pk}=\{1,2,4,8,16,32,60\}$.  Define
$\mathsf E(K)=Q^\top(BK-I_n)Q$ and $Y_\sigma(K)=\mathsf E(K)F_\sigma$.
If $\widehat M_\sigma$ is the empirical second moment of a training
$Q^\top p_\sigma$, choose $F_\sigma\in\R^{(n-1)\times(n-1)}$ with
$F_\sigma F_\sigma^\top
=0.9\widehat M_\sigma+0.1\operatorname{tr}(\widehat M_\sigma)I_{n-1}/(n-1)$.
For $\nu\in\{\mathrm{bal},\mathrm{cmd}\}$, let
$R_{\sigma,t}^\nu=C_\nu A_{\rm ED}^{16-\sigma+16(t-1)}J_Q$, where $t$ indexes
actuator commits, and put $Z_{\sigma,t}^\nu=R_{\sigma,t}^\nu Y_\sigma$.  With
$\mathcal M=\{1,\mathrm{en},\mathrm{pk}\}
\times\{\mathrm{bal},\mathrm{cmd}\}$, set
\[
\begin{aligned}
 \phi_{\sigma,(1,\nu)}&=\|Z_{\sigma,1}^\nu\|_F,&
 \phi_{\sigma,(\mathrm{pk},\nu)}
 &=\max_{t\in\mathcal A_{\rm pk}}\|Z_{\sigma,t}^\nu\|_F,\\
 \phi_{\sigma,(\mathrm{en},\nu)}
 &=\left(\sum_{t=1}^{60}\|Z_{\sigma,t}^\nu\|_F^2\right)^{1/2}.
\end{aligned}
\]
Let $\widehat\Sigma:=\{0,8,10,11,14,15\}$.  All these quantities depend on
$K$; normalize them by
$s_a:=\max_{0\leq\sigma<16}\phi_{\sigma,a}(K_{\rm top})>0$.  Here
$\mathcal K_r$ constrains edge row $e$ to $\mathcal V_e(r)$.  In the next sum,
$(\sigma,\nu)\in\widehat\Sigma\times\{\mathrm{bal},\mathrm{cmd}\}$, and
\[
\begin{aligned}
 \mathcal J_{\widehat\Sigma}^{\rm reg}(K)
 &=\frac{1}{2|\widehat\Sigma|}\sum_{\sigma,\nu}
 \left(\frac{\phi_{\sigma,(\mathrm{en},\nu)}}{s_{(\mathrm{en},\nu)}}\right)^2\\
 &\quad+\frac{\|KQ\|_F^2}{\|K_{\rm top}Q\|_F^2}.
\end{aligned}
\]
Validation selects $K_{\rm com}$ by solving
\begin{equation}
\begin{aligned}
 \min_{\substack{K\in\mathcal K_3\\\gamma\geq0}}\quad&
 \gamma+10^{-4}\mathcal J_{\widehat\Sigma}^{\rm reg}(K)\\
 \text{s.t.}\quad&\|KQ\|_F\leq1.25\|K_{\rm top}Q\|_F,\\
 &\phi_{\sigma,a}(K)\leq\gamma s_a,\quad
 (\sigma,a)\in\widehat\Sigma\times\mathcal M .
\end{aligned}
\label{eq:feeder-common-reset}
\end{equation}
We also compute a phase-aware map and, from separate data, a phase-zero map.

For test trajectory $j$, let
$e_{j,\sigma}(K)=(BK-I_n)p_{j,\sigma}$.  Retaining the primal state gives
$\delta x_{j,\sigma,1}=-\alpha e_{j,\sigma}(K)$ and
$\delta u_{j,\sigma,1}=S\delta x_{j,\sigma,1}$.  At the next actuator commit,
$\operatorname{col}(\delta x_{j,\sigma}^{\rm com},
\delta p_{j,\sigma}^{\rm com})
=A_{\rm ED}^{16-\sigma}\operatorname{col}(0,e_{j,\sigma}(K))$ and
$\delta u_{j,\sigma}^{\rm com}=S\delta x_{j,\sigma}^{\rm com}$.
Let $\mathcal P_{\rm AC}(\ell,u)$ be the slack power returned by AC power flow
at load $\ell$ and command $u$.  We report
\begin{align*}
 D_j(K)=10^3\max_{0\leq\sigma<16}\bigl|
 &\mathcal P_{\rm AC}(\ell_j,u_j^{\rm src}+\delta u_{j,\sigma}^{\rm com})\\[-1mm]
 &-\mathcal P_{\rm AC}(\ell_j,u_j^{\rm src})\bigr|\ {\rm kW},
\end{align*}
and $\rho_{\rm med}:=\operatorname{median}_j
[1-D_j(K_{\rm com})/D_j(K_{\rm top})]$.  Exact transfer gives $D_j=0$;
otherwise $D_j$ is the held-out slack-power change at fixed load.  The empirical
95th percentile of 1,280 source-only training/validation one-step changes is
$17.479$ kW.

Figure~\ref{fig:numerical-results}(c) uses, for each method and case, the phase
with the largest 60-commit balance peak.  The median $K_{\rm top}$ trajectory
starts at $1.89$ kW but reaches $46.21$ kW at commit five; $K_{\rm com}$ never
exceeds $7.54$ kW and is $0.375$ kW at commit 16.  Thus first-step fit misses
delayed feedback amplification.  The first-commit balance proxy and AC bump
have correlation $0.99996$ over five nonexact resets and all 120 cases.
$K_{\rm com}$ beats $K_{\rm top}$ on every trajectory, with
$\rho_{\rm med}=72.80\%$.  Identical masks isolate transient-aware jump design.
Its median AC bump is nine times below restart and $0.438$ times the natural
reference.  All
11,640 power flows converged without a new voltage-limit violation; the exact
radius-nine error was at most $8.41\times10^{-6}$ kW.  We do not model AC
optimal power flow, asynchronous updates, packet loss, or wall-clock latency.

\section{Conclusion}
\label{sec:conclusion}

We gave exact phase-blind transfer tests under local communication constraints
and a bounded-error design when exact transfer is impossible.  The reset gain
is computed offline, evaluated from current distributed memory, and shapes the
post-switch feedback transient without changing either update law.  Feasibility
depends on phase, ownership, communication radius, and retained memory.

\bibliographystyle{IEEEtran}
\bibliography{references}

\makeatletter
\def\@IEEEBIOphotowidth{0.76in}
\def\@IEEEBIOphotodepth{0.95in}
\def\@IEEEBIOhangwidth{0.88in}
\def\@IEEEBIOhangdepth{0.95in}
\def\@IEEEBIOskipN{1\baselineskip}
\makeatother

\end{document}